\documentclass[conference]{IEEEtran}
\IEEEoverridecommandlockouts
\usepackage{cite}
\usepackage{amsmath,amssymb,amsfonts}
\usepackage{algorithm,algorithmic}
\usepackage{graphicx}
\usepackage{tabularx}
\usepackage{textcomp}
\usepackage{xcolor}
\usepackage{booktabs}
\usepackage{array}
\usepackage{subcaption}
\usepackage{xurl}
\usepackage{amssymb}
\usepackage{listings}
\usepackage{xcolor}
\usepackage{enumitem}
\usepackage[most]{tcolorbox}
\usepackage{subcaption}
\usepackage{balance}
\tcbuselibrary{skins}
 
\definecolor{planframe}{HTML}{33415C}   
\definecolor{planback}{HTML}{F8F9FB}    
\definecolor{planaccent}{HTML}{2B5C8A}  
\definecolor{planmute}{HTML}{6B7280}    
\definecolor{chipbg}{HTML}{EAEEF3}      
\definecolor{chipfg}{HTML}{33415C}
\definecolor{kw}{HTML}{2B5C8A}\definecolor{com}{HTML}{7A8595}\definecolor{str}{HTML}{3F7A41}
 
\newcommand{\shp}[2]{
  {\setlength{\fboxsep}{2.4pt}\colorbox{planaccent}{\textcolor{white}{\sffamily\bfseries #1}}}\;%
  \textbf{#2}}

\newcommand{\accept}[1]{\textcolor{str}{\footnotesize}\emph{Acceptance Criteria:} \textit{#1}}
 
\lstdefinestyle{planpy}{language=Python,
  basicstyle=\ttfamily\scriptsize,
  keywordstyle=\color{kw}\bfseries,commentstyle=\color{com}\itshape,
  stringstyle=\color{str},showstringspaces=false,frame=none,numbers=none,
  breaklines=true,breakatwhitespace=false,columns=fullflexible,keepspaces=true,
  postbreak=\mbox{\textcolor{planmute}{$\hookrightarrow$}\,},aboveskip=2pt,belowskip=0pt}

\begin{document}

\title{Beyond Scripts: Reproducing Deep Learning Bugs by Reconstructing their Execution Contexts}
\author{
\IEEEauthorblockN{
Mehil B. Shah\IEEEauthorrefmark{1},
Mohammad Mehdi Morovati\IEEEauthorrefmark{2},
Mohammad Masudur Rahman\IEEEauthorrefmark{1},
Foutse Khomh\IEEEauthorrefmark{2}
}
\IEEEauthorblockA{
\IEEEauthorrefmark{1}Dalhousie University, Halifax, NS, Canada\\
\{shahmehil, masud.rahman\}@dal.ca
}
\IEEEauthorblockA{
\IEEEauthorrefmark{2}Polytechnique Montr\'eal, Montr\'eal, QC, Canada\\
\{mehdi.morovati, foutse.khomh\}@polymtl.ca
}
}

\maketitle

\begin{abstract}
Despite their wide adoption across domains such as healthcare, finance, and software engineering, Deep Learning (DL)-based applications remain prone to bugs, faults, and failures. Reproducing these bugs is essential for their resolution but extremely challenging, as they depend on execution conditions beyond the source code—package versions, data, configurations, and environment—that bug reports frequently omit. To address these challenges, we present \textsc{ReCon}, a novel, automated, and intelligent approach for reproducing DL bugs through execution-context reconstruction. \textsc{ReCon}'s planner analyzes the bug report and repository, synthesizes a candidate script, and derives a plan that guides three agents: an environment agent reconstructs the execution environment by building a sandbox that can run the reproduction script, a resource agent provisions the required data and configurations, and a determinism agent implements runtime controls to ensure consistent failures across reruns. We evaluate \textsc{ReCon} on 160 real-world DL bugs from 65 repositories and reproduce 129 bugs (80.63\%), 12.51\% higher than the strongest baseline, Codex (68.12\%). Two controlled studies with 47 and 24 developers show that \textsc{ReCon} increases DL bug reproduction success and reduces time and effort compared with manual reproduction and Codex, respectively.
\end{abstract}

\begin{IEEEkeywords}
DL bugs, bug reproduction, automated debugging, sandboxing, large language models
\vspace{-0.5em}
\end{IEEEkeywords}

\section{Introduction}

Artificial Intelligence (AI) has been incorporated into major application domains such as software engineering, autonomous vehicles, healthcare, and finance~\cite{mahbub2023explaining, mahbub2024predicting, grigorescu2020survey, med1, fin1}. Deep Learning (hereby DL) serves as the computational foundation for modern AI systems. According to a recent survey~\cite{marketsandmarkets2025deep}, the global DL market is projected to grow from \$25.40 billion in 2024 to \$506.75 billion by 2035, reflecting its rapid expansion across industries. However, software systems empowered by DL remain prone to bugs, faults, and failures. Unlike conventional software bugs, these defects are difficult to observe, localize, reproduce, and resolve~\cite{jahan2025towards, shah2025towards}. As a result, these defects can have major consequences, which range from silent prediction errors to safety-critical failures in deployed systems~\cite{defects4ml}. For instance, a multi-year federal investigation attributed 467 crashes, 54 injuries, and 14 deaths to Tesla's Autopilot driver-assistance system~\cite{nhtsa2024autopilot}. Moreover, these faults have caused a total loss of \$2.9 billion since 2020~\cite{patzlaff2025wake}, underscoring the need for reliable AI systems. 

\looseness=-1
The faults in AI systems (a.k.a., deep learning faults) may be introduced in various steps of the DL pipeline, including data preprocessing, model construction, training, inference, and model deployment~\cite{humbatova2020taxonomy, tensorflowprogrambugs, shah2024towards}. They can produce explicit execution failures (e.g., crashes),  behavioural failures (e.g., incorrect outputs) and even silent failures (e.g., corrupted internal state). Unlike conventional software failures, DL failures stem from artifacts beyond source code, such as data, model configurations, hyperparameters, and runtime environment. Such a heterogeneous composition and dependence on execution conditions make the DL bugs and failures difficult to resolve~\cite{shah2025towards}.

Reproduction is a required step to correcting any software bugs, including DL bugs~\cite{bettenburg2008makes, kochhar2016practitioners, shah2025towards}. Reproducing DL bugs is a challenging task due to their heterogeneous dependencies and non-deterministic behaviours~\cite{islamfse19, humbatova2020taxonomy, defects4ml, shah2025towards}. In conventional software, a failure is often tied to a code execution path, input, configuration, or external dependency~\cite{cotroneo2016bugs}. On the other hand, in DL systems, a failure could stem from the broader execution context surrounding the trained model that governs the system's decision logic. It should be noted that the model is built using heterogeneous artifacts, such as training data,  random seeds, and runtime settings~\cite{islamfse19, humbatova2020taxonomy, defects4ml}. That means, a DL system can fail or provide unexpected outputs due to defective artifacts or models although its source code and input might be correct~\cite{islamfse19, defects4ml, shah2025towards}. In other words, the whole execution context of the DL bugs must be reconstructed to reproduce their failures. Unfortunately, reconstructing the exact environment involves numerous trials and errors, demanding significant development time and effort~\cite{chirigati2016reprozip}. Bug reports submitted to bug tracking systems (e.g., GitHub, Bugzilla) also often omit critical information relevant to the execution context, such as dependencies, model state, training data, and runtime configuration~\cite{bettenburg2008makes, huang2023dependency, islamfse19, defects4ml, shah2025towards, naziri2025bugsindlls}, making the reproduction of DL bugs and failures extremely challenging~\cite{shah2025towards, defects4ml, morovati2024bug}.

Prior work has employed several techniques, including test generation, bug replay, and LLM-based script generation~\cite{kang2023large, wang2024feedback, feng2024prompting, shah2025imitation}, to support bug reproduction. However, the majority of these techniques were not designed to reconstruct the complete execution context connected to DL failures and therefore fall short due to their three key limitations:

\looseness=-1
\textbf{(a) Inapplicability to deep learning bugs:}
Existing test-generation techniques generate test cases capable of exercising a reported failure scenario~\cite{kang2023large, wang2024feedback}, whereas replay-based techniques reconstruct the event sequences triggering the failure~\cite{feng2024prompting}. These techniques assume that the software system under test is executable, and a suitable execution environment is available. Therefore, they concentrate only on the input or event sequence exposing the failure. However, those assumptions do not hold for DL bugs, which may instead stem from the environment and underlying platform (e.g., PyTorch, TensorFlow, CUDA), the execution controls (e.g., random seeds, determinism flags), and the external resources (e.g., datasets, pretrained checkpoints). Consequently, even a well-formed input or event sequence from these existing techniques is insufficient to reproduce a DL failure when the appropriate execution conditions are not available.

\textbf{(b) Incomplete execution context:} A recent work — RepGen~\cite{shah2025imitation} — synthesizes executable Python scripts to help reproduce DL bugs. However, a script alone does not capture the full execution context required for bug reproduction. For example, the script itself may not specify dependency versions, and even when they are recorded (i.e., in \textit{requirements.txt}), they might not match the reported ones. The script also does not cover the broader software environment (e.g., CUDA or OS-level dependencies) or external resources (e.g., datasets or pretrained model checkpoints). RepGen assumes that all these contextual artifacts are already present in the developer's environment during bug reproduction — an assumption that often does not hold in practice~\cite{shah2025imitation, shah2025towards}. In the absence of such context, reproducing DL bugs remains inherently challenging, regardless of the quality of the generated script.

\textbf{(c) Uncontrolled execution variance:} Modern AI systems are powered by stochastic operations, parallel numerical computation, hardware-specific kernels, complex backend algorithms, and framework runtime settings~\cite{nagarajan2018impact, pham2020problems}, leading to variance in their behaviours. Existing test-generation and replay-based techniques target conventional software (i.e., mostly deterministic), and thus do not account for such variance.  RepGen attempts to address this issue by re-executing its generated scripts multiple times and checking whether the reported failure is observed consistently across runs~\cite{shah2025imitation}. However, this strategy only detects variance rather than controlling its underlying sources (e.g., random seeds, thread limits, and backend flags). Consequently, a DL failure that manifests intermittently can still remain irreproducible, while repeated execution leads to increased cost without making the observed behaviour any less variable.

Given these limitations, we present \textsc{ReCon} (Reproduction through Execution Context Reconstruction), a \textit{novel}, multi-agent solution for reproducing deep learning bugs. Our technique goes beyond an executable script and reconstructs an appropriate execution context for each bug by employing multiple intelligent agents. First, a \textit{planner} identifies the erroneous behaviour(s) by analyzing both the bug report and the code repository, synthesises a candidate script,  and develops a reconstruction plan guiding the subsequent agents. Second, the \textit{environment agent} prepares a sandbox environment by inspecting the repository's dependency files, installing the required packages, and resolving their execution paths. Third, the \textit{resource agent} detects missing or malformed resources in the repository, creates or repairs the minimal resources needed to preserve failure-relevant properties (e.g., schema, tensor shape), and validates them through a gradual refinement. Finally, the \textit{determinism agent} mitigates the runtime variability of the target DL model by applying a runtime determinism profile to its sources (e.g., seeds, thread limits, and backend flags), and thus confirms the consistent presence of failures across multiple reruns. Once the execution context is reconstructed by these agents, \textsc{ReCon} employs an iterative process that involves executing scripts, capturing feedback, and gradual refinement of the execution context (e.g., sandbox) to reproduce a given deep learning bug. It iterates until the observed behaviour matches the reported behaviour(s) or no further context refinement is possible. To the best of our knowledge, \textsc{ReCon} is the first technique to offer an intelligent solution for reproducing deep learning bugs by reconstructing their execution context, thereby making our work \textit{novel}.

We evaluate \textsc{ReCon} on 160 real-world DL bugs from 65 repositories. Our technique successfully reproduces 129 bugs (80.63\%), outperforming six baselines, including Codex~\cite {openai_codex}, while achieving the lowest reproduction cost. Two controlled developer studies show that \textsc{ReCon} improves reproduction success and reduces time and effort over manual reproduction and Codex. Given these findings above from multifaceted evaluation, \textsc{ReCon} demonstrates strong potential for effectively supporting the developers in reproducing deep learning bugs.

We thus make the following contributions in this paper:

(a) We formulate DL bug reproduction as an execution-context reconstruction problem and address the challenges of incomplete context and model variance that the existing techniques~\cite{shah2025imitation, hu2026repo2run} struggle with.

(b) We introduce \textsc{ReCon}, a novel, multi-agent technique that can reproduce DL bugs by reconstructing their execution environment, resources, and by controlling the associated non-determinism in a closed execution-feedback loop.

(c) We evaluate \textsc{ReCon} using 160 deep learning bugs from 65 subject systems, compare it with six baseline techniques~\cite{openai_codex, hu2026repo2run, yang2024swe, openai2026gpt54, shah2025imitation}, and demonstrate its practicality through two controlled developer studies.

(d) We provide a replication package~\cite{replicationpackage} containing the implementation, dataset, and experimental results.

\begin{figure*}[t]
\captionsetup{font=small,skip=5pt}
\centering
\begin{tcolorbox}[
  enhanced,
  colback=planback,colframe=planframe,
  boxrule=0.6pt,arc=2pt,
  boxsep=0pt,
  left=6pt,right=6pt,top=4pt,bottom=4pt,
  before skip=0pt,after skip=0pt,
  overlay={
    \draw[planframe!28,line width=0.5pt]
      ([xshift=0.455\linewidth,yshift=-4pt]frame.north west)
      --
      ([xshift=0.455\linewidth,yshift=4pt]frame.south west);
  }
]
\footnotesize
\noindent
\begin{minipage}[t]{0.44\linewidth}
  \vspace{0pt}
  \shp{\,S\,}{Reproduction script (from the report)}
  \par\vspace{1pt}
  \begin{lstlisting}[
    style=planpy,
    basicstyle=\ttfamily\tiny,
    aboveskip=0.5pt,belowskip=0.5pt
  ]
class SafeTensorDataset(torch.utils.data.Dataset):
    def __getitem__(self, idx):
        with safetensors.safe_open("data.safetensors",
                framework="pt", device="cpu") as f:
            return f.get_tensor(str(idx))  # out-of-range read
    def __len__(self):
        return NUM_ITEMS + 1  # off-by-one length
loader = torch.utils.data.DataLoader(ds, num_workers=2)
for i, batch in enumerate(loader):
    ...  # worker failure is not propagated
  \end{lstlisting}
  \vspace{2pt}
  \shp{\,H\,}{Target-behaviour hypothesis}\par
  \begin{itemize}[
    leftmargin=1em,
    itemsep=1pt,topsep=1pt,parsep=0pt,partopsep=0pt,
    label=\textcolor{planaccent}{\tiny$\blacktriangleright$}
  ]
    \item \emph{Symptom:} A multi-worker \textit{DataLoader}
      hangs because a worker-side tensor-loading failure
      is not propagated to the main process.
    \item \emph{Fault class:} Data-loading/API interaction fault.
  \end{itemize}
\end{minipage}\hfill
\begin{minipage}[t]{0.53\linewidth}
  \vspace{0pt}
  \shp{\,P\,}{Reconstruction plan}\par
  \begin{itemize}[
    leftmargin=1em,
    itemsep=2pt,topsep=1pt,parsep=0pt,partopsep=0pt,
    label=\textcolor{planaccent}{\tiny$\blacktriangleright$}
  ]
    \item \textbf{Environment agent.}
      Build a Docker sandbox with the reported versions:
      Python 3.10.11, \textit{transformers} 4.28.1,
      PyTorch 2.3.0+cu121, \textit{safetensors} 0.4.3,
      and \textit{huggingface\_hub} 0.14.1.
      Budget: eight setup attempts.
      \accept{when the script launches without import or
      missing-dependency errors.}

    \item \textbf{Resource agent.}
      Create the reported \textit{safetensors} file, preserve
      the missing-key access pattern, and retain
      \textit{num\_workers=2}. Budget: twelve attempts.
      \accept{when DataLoader iteration triggers the reported
      worker-side tensor-loading failure.}

    \item \textbf{Determinism agent.}
      Infer a runtime profile from the script's CPU-only,
      multi-worker setup and replay it three times.
      \accept{when all three runs time out with the main
      process blocked.}
  \end{itemize}
\end{minipage}
\end{tcolorbox}
\vspace{0.3em}
\caption{An example of planning artifacts synthesized by \textsc{ReCon} for \textit{safetensors} issue~\#492.}
\label{fig:plan-example}
\vspace{-2em}
\end{figure*}

\section{Motivating Example}
\label{sec:motivating-example}

To demonstrate the gaps in existing literature and the need for our approach, let us consider a timeout bug reported in the \textit{safetensors} project~\cite{safetensors_issue492}. The bug occurs when a PyTorch \textit{DataLoader} reads from a \textit{safetensors} file using multiple worker processes. In particular, the exception raised in a worker process fails to propagate to the main process, causing the loader to deadlock indefinitely instead of terminating with an informative error. Even though the bug was reported with a reproduction script, it does not appear the same way everywhere. With the reproduction script, the reporter could reproduce the bug locally but not in their production environment. Moreover, it only surfaced intermittently in both environments. This inconsistency across environments and the bug's intermittency make it hard to reproduce and resolve, as acknowledged by the reporter and the project's maintainer~\cite{safetensors_issue492}.

In contrast, our approach, \textsc{ReCon}, reproduces this bug by systematically reconstructing its complete execution context. Because the report already includes a reproduction script, \textsc{ReCon} does not generate one. First, the planner classifies the bug as a timeout bug and forms a target-behaviour hypothesis~$H$: the multi-worker \textit{DataLoader} stalls because a worker-side \textit{safetensors} failure is never propagated to the main process. It then produces a reconstruction plan~$P$ with explicit acceptance criteria targeting the \textit{silent} failure (Fig.~\ref{fig:plan-example}). Guided by this plan, the environment agent builds a Docker sandbox with the dependencies specified in the bug report, and ensures that the script can be executed in the sandbox. The resource agent provisions the safetensor files specified in the bug report and executes the full script. On its first attempt, the reconstructed script reproduces the reported timeout behaviour: a worker-side \textit{safetensors} failure occurs during \textit{DataLoader} iteration, while the main process remains blocked and reaches the timeout, satisfying the acceptance criteria for the \textit{silent} failure. Finally, the determinism agent infers a runtime profile from the script's execution markers (e.g., CPU execution, \textit{num\_workers=2}, and PyTorch multiprocessing-based data loading), reruns it three times under that profile, and observes the same erroneous behaviour in every run. 

When we tried to reproduce the bug using RepGen~\cite{shah2025imitation}, its generated script could not trigger the failure because reproducing it requires a \textit{safetensors} file instantiated with the exact missing-key access pattern — an external resource that RepGen does not account for. Even after manually editing the script and providing access to the buggy file, the bug was reproduced only intermittently due to the inherent variability of RepGen's generated scripts. Thus, as shown above, our technique, \textsc{ReCon}, presents a more comprehensive solution and a better alternative when reproducing DL bugs.

\section{ReCon}
\label{subsec:mer-overview}

\begin{figure*}
    \centering
    \captionsetup{font=small}
    \includegraphics[
  width=0.6\linewidth,
  trim={23bp 20bp 23bp 24bp},
  clip
]{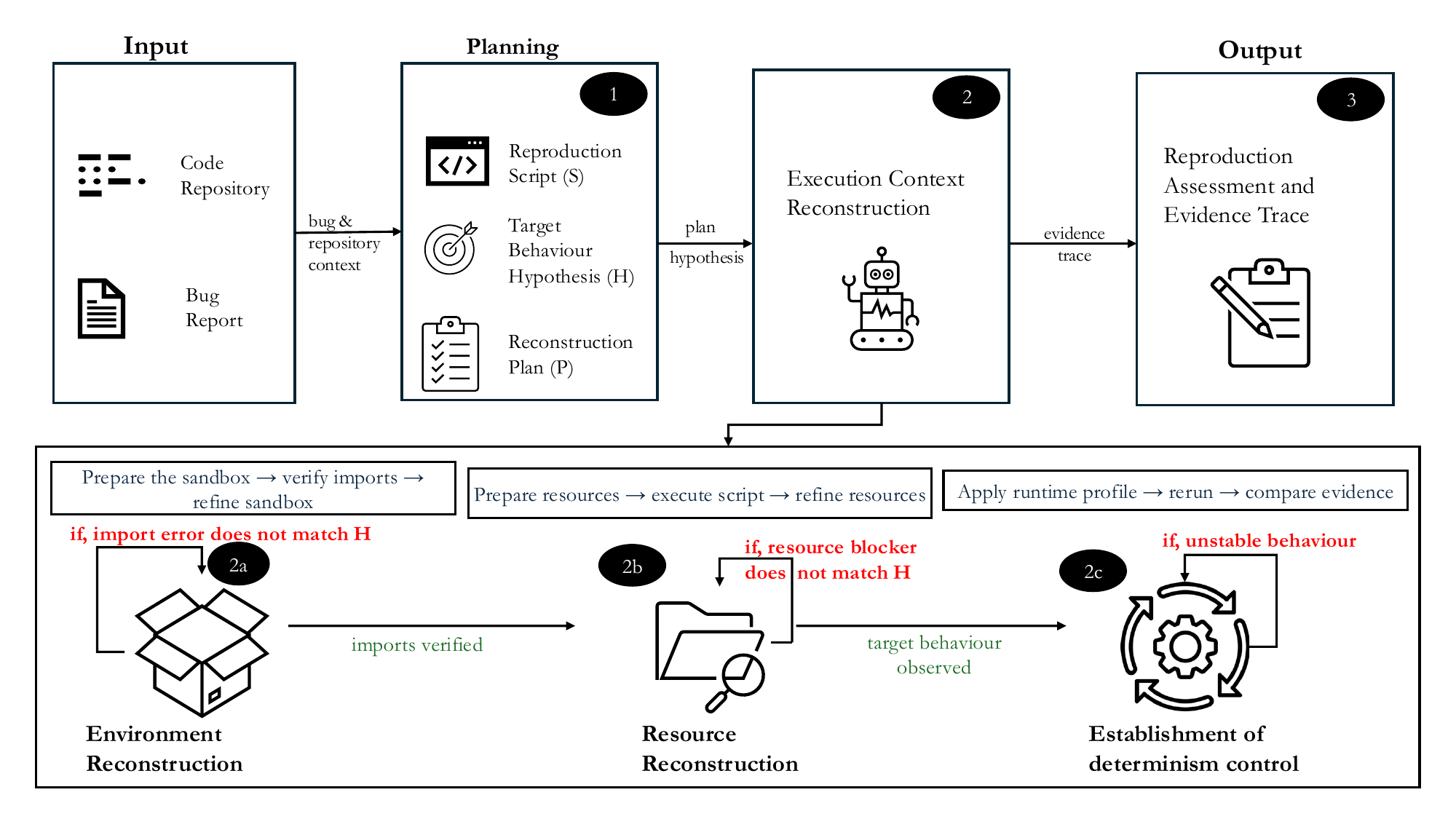}
\vspace{-0.3em}
    \caption{Schematic diagram of our proposed method, \textsc{ReCon}.}
    \label{fig:mer-workflow}
    \vspace{-1.5em}
\end{figure*}

\looseness=-1
Fig.~\ref{fig:mer-workflow} shows the schematic diagram of our proposed technique – \textsc{ReCon}. 
We discuss our major steps below.

\subsection{Stage 1 --- Planning}
\label{subsec:mer-planner}
To reconstruct an execution context for a DL bug, \textsc{ReCon} produces three artifacts in the planning stage: a reproduction script $S$, a target behaviour hypothesis $H$, and a reconstruction plan $P$ (Step 1, Fig.~\ref{fig:mer-workflow}). The reproduction script is a code snippet that must be executed to reproduce the DL bug. The hypothesis specifies what behaviour must be observed to confirm the bug reproduction. On the other hand, the plan specifies how subsequent agents should reconstruct the execution environment, data, configuration, and determinism controls to reach the target erroneous behaviour. 

First, if the bug report does not include a reproduction script, \textsc{ReCon} synthesizes an initial script $S$ (Step 1, Fig.~\ref{fig:mer-workflow}) by invoking RepGen~\cite{shah2025imitation} with the bug report and the repository context. Second, the planner leverages an LLM (e.g., \textit{gpt-5-nano}) to construct the hypothesis $H$. In particular, it captures the failure symptoms (e.g., exceptions, crashes, stack trace fragments) from the bug report and hypothesizes a root cause of the bug. It also classifies the reported bug based on an existing taxonomy of deep learning faults~\cite{humbatova2020taxonomy}. Finally, the planner builds the reconstruction plan $P$, specifying each agent's intervention space, evidence requirements targeting $H$, and a retry budget. In particular, it captures appropriate, execution-specific signals such as GPU dependencies, network access, data-loading requirements, and determinism controls from the bug report and the script and leverages them to propose a candidate set of steps and actions (a.k.a., reconstruction plan) for each agent. 

\subsection{Stage 2 --- Execution Context Reconstruction}
\label{subsec:mer-reconstruction}
In this stage, \textsc{ReCon} uses the planning artifacts and reconstructs an appropriate execution context for a given DL bug by coordinating three agents -- the environment agent, the resource agent, and the determinism agent (Step 2, Fig.~\ref{fig:mer-workflow}). We discuss the role of each agent within our context reconstruction pipeline as follows.

\subsubsection{Environment reconstruction}
\label{subsec:mer-environment}

\looseness=-1
The environment agent constructs a runnable sandbox environment through a verification-refinement loop (Step 2a, Fig.~\ref{fig:mer-workflow}). We discuss the workflow of the environment agent below.

\textbf{Dependency resolution:} Our agent first constructs a candidate dependency set for the sandbox. It analyzes the reproduction script and the surrounding repository context (e.g., \textit{pyproject.toml}, \textit{requirements.txt}) to identify the dependency files, setup metadata, and framework requirements. It then queries the \textit{pip} dependency resolver~\cite{pipresolver} to check package compatibility, resolve transitive dependencies, and identify version constraints~\cite{wang2020watchman}. Then, an LLM (e.g., \textit{gpt-5-nano}) accepts these signals (resolver's output, declaration files, and script's imports) to synthesize a candidate dependency set.

\textbf{Version selection and sandbox construction:} Using the dependency set above, our agent first constructs an explicit, inspectable environment specification, ensuring its replicability and transparency. Then, it sends the specification to an LLM to generate a Dockerfile~\cite{horton2019dockerizeme}. To confirm that the Dockerfile is well-formed and builds successfully, the agent applies two validation checks: a check for syntactic correctness, and a check for a valid Docker image. If either check fails, the agent feeds the error back to the LLM as diagnostic feedback and \emph{regenerates} the Dockerfile, repeating this generate-and-validate cycle until both checks pass or the retry budget in $P$ is exhausted. Once the Dockerfile passes both checks, our agent builds the Docker-based sandbox.

\looseness=-1
\textbf{Iterative environment repair:} Once the sandbox is constructed, the agent runs appropriate checks to verify that all modules required by the reproduction script can be successfully loaded in the sandbox. In the case of any loading failure, the agent enters the sandbox repair loop consisting of three steps~\cite{hu2026repo2run, bouzenia2025executionagent}. First, it \emph{diagnoses} the failure by parsing relevant artifacts (e.g. installation logs, import traces, and error messages) and identifying the root cause~\cite{pllm2025, mukherjee2021pydfix}. Second, it applies an appropriate repair strategy to the sandbox (e.g., installing missing packages, resolving variables) based on the existing literature~\cite{cheng2022conflict}. Finally, the agent \emph{re-validates} the sandbox by rebuilding and checking for its successful loading of dependencies required by the reproduction script. The repair loop iterates until all required modules load successfully or the retry budget in $P$ is exhausted. Finally, a sandbox capable of loading the reproduction script and accepting execution commands, is sent to the resource agent for further enhancement.

\subsubsection{Resource reconstruction}
\label{subsec:mer-data}
\looseness=-1
The resource agent equips the sandbox with the data and configuration needed to expose the target erroneous behaviour (Step 2b, Fig.~\ref{fig:mer-workflow}). It also executes the reproduction script in the sandbox, captures its execution feedback, and further enhances the sandbox in a loop. We discuss the workflow of the resource agent below.

\looseness=-1
\textbf{Resource reference extraction:} The agent first parses the Abstract Syntax Tree (AST) of the reproduction script $S$ to identify its \textit{candidate resource references} (e.g., local paths, dataset references, model files, data-loader calls, configuration files, and URLs). Then, it classifies each candidate into one of seven resource types (Table~\ref{tab:resource_profile}), building on established taxonomies of software resources and machine-learning artifacts~\cite{schlegel2023management, xu2015systems, cesarano2026grand}. This classification helps us prepare the resources from each reference (e.g., remote references are downloaded; structured files are reconstructed). The agent then resolves the path and format of each reference (e.g., encoding, serialization) against the file structure of the target repository, discarding the references pointing to non-existent or invalid resources. From the surviving references, an LLM (e.g., \textit{gpt-5-nano}) synthesizes the list of \textit{required resource artifacts} to be provisioned in the sandbox and consumed by the reproduction script during execution.

\looseness=-1
\textbf{Availability, access cost, and role assessment:} Once the required artifacts are identified, the agent uses an LLM to assess each one along three dimensions: its availability, cost of access, and semantic role. First, reflecting how resources are typically encountered in practice~\cite{siddiq2025large}, our agent assigns each resource to one of five availability/cost states (Table~\ref{tab:resource_profile}). Second, it determines the reported failure's dependency on the resource's structure or its values. A resource is marked \emph{structural} when the failure is likely triggered by its shape, schema, format, layout, or record count, and \emph{value-sensitive} when the failure depends on its contents (e.g., dataset scale, labels, or data distribution). Together, these assessments determine the resource-preparation strategy applied in the next step.

\begin{table}[t]
\centering
\captionsetup{font=small,skip=3pt}
\caption{Properties of resources used in context reconstruction}
\label{tab:resource_profile}
\begingroup
\footnotesize
\setlength{\tabcolsep}{3pt}
\renewcommand{\arraystretch}{0.95}
\setlength{\aboverulesep}{1.5pt}
\setlength{\belowrulesep}{1.5pt}
\begin{tabular}{@{}p{0.18\linewidth}
  p{\dimexpr0.82\linewidth-2\tabcolsep\relax}@{}}
\toprule
\textbf{Dimension} & \textbf{Possible values} \\
\midrule
Type & Dataset/layout; configuration/metadata; model checkpoint;
tokenizer; environment variable; remote reference; inline input. \\
Availability & Available; partially available; missing. \\
Access cost & Lightweight; heavy; reconstructable; downloadable. \\
Role & Structural; value-sensitive. \\
\bottomrule
\end{tabular}
\endgroup
\vspace{-2.5em}
\end{table}

\textbf{Constrained resource preparation:} Guided by the type, availability, access cost, and role assessment above, our agent provisions minimal resources into the sandbox. The resource type determines the initial preparation strategy. Inline inputs already exist in the reproduction script $S$, and therefore require no external provisioning. For the remaining resource types, the agent uses availability, access cost, and role to decide how the artifact should be prepared. If an artifact is \textit{available} and \textit{lightweight}, the agent copies it unchanged. If it is \textit{available} but \textit{heavy}, the agent builds a minimal version only when the resource is structural; otherwise, it preserves the original artifact when possible. If the artifact is \textit{missing} and \textit{reconstructable}, the agent regenerates it at the required path, preserving either its structure or value. If it is \textit{missing} but \textit{downloadable}, the agent downloads it within the resource budget. If it is \textit{partially available}, the agent copies the available parts and reconstructs the missing structure or values.

\textbf{Execution feedback and refinement:} Using the resources above, our agent executes the reproduction script in the sandbox and records its execution behaviour from various sources (e.g., exit status, output and error logs, stack trace). If the observed behaviour does not match $H$, the agent enters a three-step loop. First, it \emph{compares} the semantic equivalence between the observed and reported erroneous behaviour (e.g., exception type, stack-frame location, or metric deviation) by employing the LLM as a judge. Second, it \emph{diagnoses} the mismatch and identifies the missing, malformed or incorrectly categorized resource artifacts. Finally, it \emph{refines} the relevant resource artifact within the retry budget, by either adjusting the provisioned resource (e.g., adding samples, restoring fields, replacing synthetic placeholders, or correcting configuration values) or correcting the resource classification. The loop terminates when the observed behaviour matches $H$, when two consecutive attempts yield the same behaviour~\cite{chen2025steering, madaan2023self}, or when the retry budget in $P$ is exhausted. Then, the enhanced sandbox capable of executing the reproduction script is sent to the next step for variability control.

\subsubsection{Establishment of determinism control}
\label{subsec:mer-determinism}
\looseness=-1
To ensure consistent reproduction of DL bugs, the determinism agent reconstructs appropriate runtime controls within the sandbox (Step 2c, Fig.~\ref{fig:mer-workflow}). We discuss the workflow of the determinism agent as follows.

\textbf{Nondeterminism assessment:}
Our agent first leverages an LLM (e.g., \textit{gpt-5-nano}) to identify potential sources of nondeterminism using both static evidence (e.g., bug report and reproduction script) and execution evidence (e.g., prior execution logs) and to categorize them. If no source of nondeterminism is identified, the agent returns the execution logs and the reconstructed execution context to Stage 3 for final reproduction assessment.

\textbf{Controlled execution with \textit{libdeterminism}:}
We implement \textit{libdeterminism}, a runtime manipulation library based on existing guidelines~\cite{chen2022towards, srivastava2024optimistic}, to enforce determinism during our program execution. Our agent first constructs a runtime profile by converting each category into an entry. When the bug report or prior executions provide explicit values, these values take precedence over inferred values. Based on this runtime profile, which captures sources of variability, their types, and mitigation strategies, \textit{libdeterminism} implements appropriate variability controls in two layers. First, our library intercepts low-level system calls targeting operating system entropy, timing, and filesystem traversal. Second, \textit{libdeterminism} applies non-intercepted controls through process initialization. The sandbox launcher sets fixed environment variables before Python starts, including seeds, thread limits, and framework-specific deterministic settings. Then, the agent leverages the Python initialisation hook to seed the runtime and numerical libraries, and applies PyTorch or TensorFlow deterministic APIs when those libraries are imported. Because both layers are installed within the sandbox environment, the same runtime profile remains active across multiple runs of a reproduction script, ensuring consistent behaviour.

\textbf{Stability comparison and refinement:} The determinism agent captures the repeated executions and compares them with the behaviour relevant to the reported bug (i.e., $H$). The behaviour is considered stable when the relevant information (e.g., failure mode, stack signature, verifier result, and output pattern) remains consistent across repeated controlled runs. In the case of behavioural inconsistency, the agent iteratively refines the profile by employing either lighter controls (e.g., further restricting thread-level parallelism) or escalating to stricter ones (e.g., enforcing a fixed entropy stream across runs). If the behaviour cannot be made consistent within the retry budget, \textsc{ReCon} marks the bug as \textit{unresolved}.

Once the behaviour is stable or no further refinement is feasible, the agent sends the gathered evidence, including runtime profile, \textit{libdeterminism} configuration, repeated-run outcomes, stability assessment, and unresolved variation, to the reproduction assessment stage. 

\subsection{Stage 3 --- Reproduction Assessment}
\label{subsec:mer-assessment}
\looseness=-1

In the final stage, \textsc{ReCon} consolidates the evidence gathered during execution context reconstruction, employs the LLM as a judge, and delivers a developer-facing verdict for the DL bug (Step 3, Fig.~\ref{fig:mer-workflow}). The LLM has been found reliable at comparing two concrete pieces of evidence (i.e., observed execution behaviour against the reported behaviour captured in $H$)~\cite{wang2025can, ahmed2025can}. If the evidence satisfies $H$, \textsc{ReCon} records the bug as \emph{reproduced} and offers the corresponding artifacts, including the output/error logs, and execution outcomes across multiple runs. If execution remains blocked, shows no relevant evidence, or follows a path unrelated to $H$, our technique marks the outcome as \emph{unreproduced} or \emph{inconclusive}. Alongside the verdict, \textsc{ReCon} delivers an evidence trace comprising the reconstructed execution context (i.e., the sandbox, provisioned resources, and determinism profile) and the per-run execution records. By grounding every verdict in observed execution behaviour, \textsc{ReCon} instills developers' confidence in each decision. Besides, it equips them with a fully reconstructed execution context that can be leveraged to bootstrap the DL bug reproduction process.

\subsection{Implementation of \textsc{ReCon}}
\label{subsec:mer-implementation}

\looseness=-1
We implement \textsc{ReCon} as an agentic pipeline using LangGraph~\cite{langgraph}. We record each bug reproduction attempt by capturing \textsc{ReCON's} intermediate artifacts, execution evidence, and final outcomes in structured JSONL files, and employ LangSmith~\cite{langsmith} for observability and auditability. We optimize the prompts used by its LLM judge in the assessment module using DSPy. In particular, we use 20\% of RepGen's dataset~\cite{shah2025imitation}, stratified by Humbatova et al.'s bug types, and employ Cooperative Prompt Optimisation (COPRO) (breadth $=5$, depth $=3$) for prompt tuning. Three of our baselines (GPT-5.4, Codex, and SWE-Agent) also received three identical few-shot examples from RepGen covering GPU, API, and data bugs. We manually verified that tuning/few-shot examples did not overlap with \textsc{ReCon}'s dataset, preventing data leakage. 

\textsc{ReCon} uses RepGen with OpenAI's gpt-5-nano and a temperature of 0 to reduce its generation variability. Hence, all reported token usage, runtime, and LLM API costs include RepGen’s measures. By default, it uses a retry budget of five for environment reconstruction, resource reconstruction, and controlled determinism reruns~\cite{wang2024aegis}, with each execution capped at 3,600 seconds. These budgets prevent runaway operations while allowing agents to respond to build errors, runtime failures, missing resources, and unstable outputs.

Experiments are conducted on a local server with an Intel Xeon w7-3545 CPU, 256~GB of RAM, and an NVIDIA RTX PRO 6000 Blackwell Max-Q GPU with 96~GB of GPU memory. We ran \textsc{ReCon}'s complete pipeline three times and report average performance and between-run variability (check Tables~2 and~3).

\section{Experiment}

We curate a benchmark dataset of 160 real-world DL bugs from 65 repositories and evaluate \textsc{ReCon} in bug reproduction using four standard metrics. To place our work in literature, we compare \textsc{ReCon} against six appropriate baselines, perform an ablation study, and conduct two controlled studies with 47 and 24 developers. In our experiments, we thus answer four research questions as follows:

\textbf{RQ1:} (a) How effectively does \textsc{ReCon} reproduce deep learning bugs? (b) Can it outperform state-of-the-art techniques in reproducing deep learning bugs?

\textbf{RQ2:} How do environment reconstruction, data and configuration reconstruction, and determinism enforcement contribute to \textsc{ReCon}'s bug reproduction capability?

\textbf{RQ3:} What are the current limitations of \textsc{ReCon}, and what types of deep learning bugs remain difficult to reproduce?

\textbf{RQ4:} Does the sandbox constructed by \textsc{ReCon} help developers reproduce deep learning bugs?

\subsection{Dataset Construction}
\label{subsec:dataset-construction}

\looseness=-1
Using deep learning-specific keywords~\cite{shah2025towards, shah2025imitation}, we perform keyword search on GitHub, and collect 191{,}135 repositories. Then, we retain 64{,}839 active repositories with at least one push to the main branch in the last two years (1 January 2024 - 1 March 2026)~\cite{shah2025imitation, defects4ml}. We then apply popularity and maintenance filters to them and retain repositories with at least 500 stars, 10 watchers, and 10 closed issues, following prior work~\cite{shah2025imitation, defects4ml}. These filters exclude low-quality repositories, ensuring a sufficient history of reported and resolved bugs, and thus result in 362 repositories. We then collect 14{,}237 closed issues from these repositories and randomly sample 385 issues using a 95\% confidence level and a 5\% error margin~\cite{defects4ml}. Two authors inspect each issue and, when available, the linked pull requests, fix commits and developer-provided reproduction information. They also remove all non-bug issue reports, including feature requests, questions, and documentation changes. For each remaining bug report, the authors attempt to reproduce the reported erroneous behaviour in an isolated execution environment (e.g., a separate virtual environment). Bugs that cannot be reproduced within a three-hour time window are marked as \textit{non-reproducible}, consistent with the threshold used in prior work~\cite{wang2024feedback, shah2025imitation, mondal2019can}. Bugs reproduced within the time limit are included in the benchmark dataset, and their evidence of reproduction is thoroughly recorded. This process resulted in 160 reproducible DL bugs from 65 repositories and required $\approx$260 person-hours. To facilitate transparency and reproducibility, all materials used in this study are made publicly available through the replication package~\cite{replicationpackage}.

\vspace*{-1mm}
\subsection{Selection of Baseline Techniques}
\label{subsec:baseline-selection}

\looseness=-1
We compare \textsc{ReCon} against six baseline techniques. Since no prior technique reconstructs the execution context of deep learning bugs, we select baselines with capabilities relevant to bug reproduction and adapt them to our task. Repo2Run~\cite{hu2026repo2run} automatically builds Docker-based environments to enable testing of a \textit{conventional} software repository, making it methodologically relevant to \textsc{ReCon}, which also constructs a sandbox. SWE-Agent~\cite{yang2024swe} is an established issue-resolution agent that recovers repository conditions to reproduce and fix software bugs, making it a relevant baseline for our comparison. GPT-5.4, a strong general-purpose frontier model adopted by software practitioners, is a natural baseline for comparison. Codex, powered by GPT-5.3-Codex, is a repository-level coding agent that demonstrates state-of-the-art performance on software engineering tasks (e.g., issue resolution)~\cite{openai2026gpt53codex}, making it a relevant baseline. However, RepGen~\cite{shah2025imitation} is the only technique specifically designed for DL bug reproduction, making it the closest baseline to \textsc{ReCon}. We replicate Repo2Run, SWE-Agent, and RepGen using their official replication packages, provide them with appropriate inputs (e.g., bug report, code repository), and collect their synthesized code or sandbox for our experiment. For the GPT-5.4, Codex, and SWE-Agent baselines, we adopt few-shot prompting with a total of three examples, as suggested by the existing work~\cite{shah2025imitation}. We maintain the same few-shot examples across all three baseline techniques but tailor the instructions and output format to each technique's workflow. All baselines receive identical repositories, bug reports, hardware (e.g., GPUs), network and Docker access, a 1-hour timeout per bug, and the same verification protocol. Except for standalone GPT-5.4, they inspect code, execute commands, and revise outputs using feedback through their native harnesses and tools, without additional retry, model-call, or token limits. For all baselines, we record the generated outputs and manually verify them using the verification protocol from prior work~\cite{shah2025imitation, shah2025towards}.

\subsection{Developer Study}
\label{subsec:developer-study}

\looseness=-1
We conduct two controlled developer studies to determine whether \textsc{ReCon} helps software developers reproduce DL bugs in practice. Study~1 examines its benefits over manual bug reproduction, while Study~2 compares it with Codex. We recruit participants through developers' mailing lists, professional networks, and their contribution histories at the benchmark repositories. Each participant self-reports their professional role, DL debugging experience, framework familiarity, and debugging frequency. Study~1 included 47 participants, whom we assigned to either a control group ($n=22$) or an experimental group ($n=25$) to balance experience levels between the groups. Median DL debugging experience was comparable between the groups ($7.45$ years for control vs.\ $7.40$ years for experimental), with similar familiarity with PyTorch ($19/22$ vs.\ $22/25$), TensorFlow ($18/22$ vs.\ $20/25$), and Keras ($16/22$ vs.\ $18/25$). Study~2 used the same recruitment channels but excluded the participants from Study~1 to avoid potential bias from their prior exposure to \textsc{ReCon}. It included 24 participants, with a median DL debugging experience of $7.5$ years.

We select two bugs from our dataset based on their reproduction difficulty, estimated completion time (i.e., manual reproduction time and \textsc{ReCon}'s runtime), and bug type. We assess their difficulty based on the number of steps, complexity of \textsc{ReCon}'s execution trajectories and the effort required for environment setup, data preparation, and GPU configuration. In Study~1, each participant receives one easy and one difficult bug, together with the corresponding bug report, repository link, and bug-inducing commit. The control group reproduces the bugs manually by identifying the required setup, dependencies, and execution steps. The experimental group uses \textsc{ReCon}, installed via \textit{pip}, to construct the sandbox, synthesize the reproduction script, and execute it within the sandbox.

Study~2 compares \textsc{ReCon} with Codex using six bugs not used in Study~1. These bugs were selected through stratified sampling across difficulty levels and comprise two easy, two medium, and two difficult bugs. Each participant attempts all six bugs using both tools. We adopt a crossover design~\cite{vegas2016crossover,vasileiou2026knowledge} and randomize the order of bugs for each participant. We also randomize the order in which each participant uses Codex and \textsc{ReCon} for each bug to mitigate potential ordering and learning effects. Both attempts use the same inputs and equivalent resource access, with each attempt starting in a clean sandbox and a new tool session without artifact transfer.

\looseness=-1
In both studies, participants self-report the reproduction outcomes and total reproduction time, covering setup, dependency and resource preparation, execution, interventions, and verification. After each attempt, they report their confidence, provide evidence and feedback, and complete a NASA-TLX-style questionnaire using 5-point scales for mental demand, physical demand, temporal demand, performance, effort, and frustration. To reduce potential fatigue effects, we allow participants to take breaks between attempts but ask them to exclude break time from their reported reproduction time. After completing their tasks, they evaluate overall reproduction support (e.g., effectiveness, setup effort) and suggest improvements. In Study 1, the experimental group additionally evaluates ReCon's consistency, reusability, and diagnostic usefulness. In Study 2, participants compare Codex and ReCon on setup, script generation, execution, and verification, and report their tool preference. The replication package~\cite{replicationpackage} includes anonymized responses, task assignments, outcomes, and analysis scripts from both studies to support further replications and third-party reuse.

\subsection{Metrics}
\label{subsec:metrics}

We evaluate each technique using four metrics: success rate, time to reproduce, tokens consumed, and monetary cost.

\textbf{Success Rate (SR)} measures the percentage of bugs reproduced by a technique. A bug is considered reproduced when the observed behaviour and the reported behaviour match under our verification protocol.

\looseness=-1
\textbf{Time to Reproduce (TTR)} measures the time from the start of a bug reproduction attempt to an LLM-based verification of the reproduction. For unsuccessful attempts, we record the time until termination, a timeout, or exhaustion of the retry budget.

\textbf{Tokens Consumed} measures the total input and output tokens spent by a technique during a reproduction attempt.

\textbf{Cost} measures the monetary cost involving LLM calls for each reproduction attempt, computed from input and output token counts and token prices at the time of evaluation.

\begin{table*}[t]
\centering
\captionsetup{font=small,skip=3pt}
\caption{Effectiveness of \textsc{ReCon} for DL Bug Reproduction}
\label{tab:rq1_results}
\begingroup
\renewcommand{\arraystretch}{0.75}
\setlength{\aboverulesep}{1pt}
\setlength{\belowrulesep}{1pt}
\resizebox{0.9\textwidth}{!}{%
\begin{tabular}{llrrrrr}
\toprule
\textbf{Technique} &
\textbf{Model} &
\textbf{Reproduced $\uparrow$} &
\textbf{Success Rate $\uparrow$} &
\textbf{Avg. Tokens $\downarrow$} &
\textbf{Avg. Runtime $\downarrow$} &
\textbf{Avg. Cost $\downarrow$} \\
\midrule
\textbf{\textsc{ReCon}} & gpt-5-nano & \textbf{129} & \textbf{80.63\% $\pm$ 5.97\%} & 56,184.72 & 195.97s & \textbf{\$0.0126} \\
Codex & GPT-5.3-Codex & 109 & 68.12\% $\pm$ 7.22\% & 52,936.45 & 122.27s & \$0.4169 \\
RepGen & GPT-5.4 & 91 & 56.88\% $\pm$ 7.67\% & 114,478.15 & 411.49s & \$1.0017 \\
GPT-5.4 with Feedback & GPT-5.4 & 32 & 20.00\% $\pm$ 6.20\% & 186,427.83 & 183.87s & \$1.6312 \\
Repo2Run & GPT-5.4 & 29 & 18.12\% $\pm$ 5.96\% & 57,318.64 & 84.67s & \$0.5015 \\
GPT-5.4 & GPT-5.4 & 20 & 12.50\% $\pm$ 5.13\% & \textbf{44,206.91} & \textbf{56.07s} & \$0.3868 \\
SWE-Agent & GPT-5.4 & 18 & 11.25\% $\pm$ 4.90\% & 329,845.27 & 205.61s & \$2.8861 \\
\bottomrule
\end{tabular}%
}
\endgroup
\vspace{-2.2em}
\end{table*}

\subsection{\textbf{Answering RQ$\mathbf{_1}$}: Effectiveness \& Comparison}

\looseness=-1
\textbf{Effectiveness of \textsc{ReCon}.}
As shown in Table~\ref{tab:rq1_results}, \textsc{ReCon} reproduces 129 of 160 DL bugs, achieving a success rate of 80.63\% $\pm$ 5.97\%, and showing that execution context is effective for reproducing DL bugs. Unlike existing alternatives generating a reproduction script or making a repository executable, \textsc{ReCon} reconstructs the comprehensive execution context --- sandbox environment, data and configuration resources, and variability controls, recreating the erroneous behaviour consistently~\cite{shah2024towards,islamfse19}. Our technique costs \$0.0126 per bug and 56,184.72 tokens per bug. On average, it takes 195.97s per reproduction attempt, including sandbox construction, resource preparation, implementation of determinism control, execution, and verification against the reported behaviour. Thus, \textsc{ReCon} achieves a promising reproduction rate while keeping cost low and acceptable.

\textbf{Validation of \textsc{ReCon}'s Reproductions.}
To ensure that \textsc{ReCon} reproduces the reported DL bugs rather than unrelated failures, we validate all of its 129 reproductions against developer fixes and ground-truth execution trajectories, including 25 using synthesized or minimized resources.

\textit{Validation against developer fixes.}
For each bug, we applied the corresponding developer fix to \textsc{ReCon}'s reproduction artifact and repeated the execution under identical conditions. We confirmed a reproduction when the failure manifested before the fix and disappeared afterward. Using this procedure, we confirmed 122 of the 129 reproduced failures (94.57\%). Of the remaining seven cases (5.43\%), six were not confirmed because their target bug remained present after applying the fix. Finally, the remaining one was inconclusive because applying the fix introduced a new failure that prevented verification of the original bug. These findings indicate that \textsc{ReCon} successfully reproduces failures addressed by the developers’ fixes, supporting its practical applicability.

\looseness=-1
\textit{Comparison with ground-truth trajectories.}
We compared all 129 reproductions with their ground-truth trajectories in terms of their failure-triggering operations, order, and execution conditions. In 125 cases (96.90\%), the operations followed the same order as the ground truth. The remaining four cases (3.10\%) differed slightly in implementation but retained the same failure-triggering sequence. Thus, all 129 cases reproduced the reported DL failures rather than similar symptoms from unrelated faults.

\textbf{Comparison with baseline techniques.}
As shown in Table~\ref{tab:rq1_results}, \textsc{ReCon} outperforms all six baselines in terms of reproduction success and cost. The strongest baseline is Codex, which reproduces 109 bugs with a success rate of 68.12\%. \textsc{ReCon} reproduces 20 more bugs than Codex, achieving a success rate of 80.63\%. RepGen, the closest DL-specific baseline, reproduces 91 bugs (56.88\%), underscoring the benefits of \textsc{ReCon}'s sandbox in bug reproduction. The remaining baselines reproduce substantially fewer deep learning bugs: GPT-5.4 with Feedback reproduces 32 bugs (20.00\%), Repo2Run reproduces 29 bugs (18.12\%), GPT-5.4 reproduces 20 bugs (12.50\%), and SWE-Agent reproduces 18 bugs (11.25\%).

\begin{figure}
\centering
\captionsetup{font=small}
\includegraphics[width=0.45\linewidth]{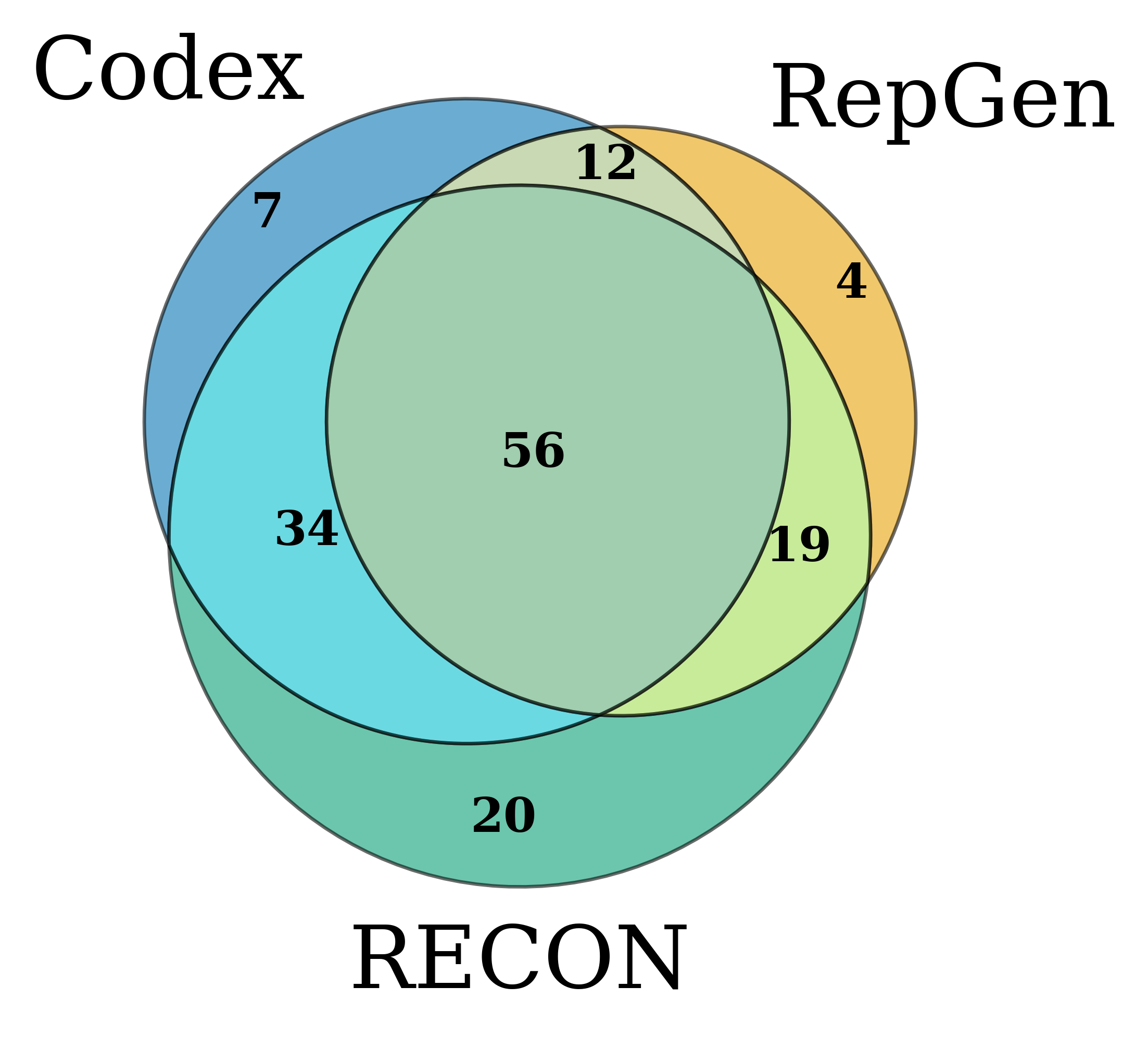}
\vspace{-0.5em}
\caption{Codex vs. \textsc{ReCon} vs. RepGen}
\label{fig:rq1_overlap}
\end{figure}

\looseness=-1
We also investigate why \textsc{ReCon} outperforms the baseline techniques. Codex can inspect software repositories, run commands, and iteratively attempt to reproduce bugs, making it the strongest baseline in our experiment~\cite{jimenez2024swe,yang2024swe}. However, our manual analysis reveals three key weaknesses in Codex's reproduction strategy. First, Codex lacks a goal-driven approach. Even if it is instructed to target the reported DL failure, it proceeds without maintaining an explicit hypothesis of the target behaviour~\cite{zhu2025llm}. Second, its lack of an explicit goal causes Codex to explore the repository inefficiently, accumulating excessive context across iterations. Finally, the accumulated context forces Codex to perform context compression, causing its trajectory to drift toward normal execution rather than the faulty one (a.k.a., bugs), as also evidenced by existing literature~\cite{deng2025swe}. In contrast, \textsc{ReCon} maintains the target-behaviour hypothesis $H$ throughout planning, environment setup, resource reconstruction, determinism control, and final verification, making our reproduction attempt \textit{goal-driven}. RepGen retrieves DL-specific context and synthesizes candidate reproduction scripts using a generate-validate loop~\cite{shah2025imitation}. However, it assumes that the dependencies, resources, and runtime are already present, which is not always true. In other words, RepGen does not reconstruct the required execution context (e.g., sandbox, resources), and, consequently, fails to reproduce such bugs that are intermittent or depends on a specific environment, dataset, or configuration. \textsc{ReCon} addresses these cases not only by synthesizing a script but also by reconstructing an appropriate execution context. From a head-to-head comparison with these techniques (Fig.~\ref{fig:rq1_overlap}), we note that \textsc{ReCon} reproduces more unique DL bugs, corroborating this analysis.

\looseness=-1
The other baselines with relevant capabilities fail to address the multifaceted challenges of reproducing DL bugs. Experiments with GPT-5.4 show that few-shot prompting alone is insufficient to reproduce DL failures. Incorporating execution feedback helps (i.e., GPT-5.4 with Feedback baseline), but it only informs the model of the latest runtime error and does not indicate whether the required change concerns dependencies, data, configuration, or nondeterminism~\cite{madaan2023self}. Repo2Run builds a sandbox similar to \textsc{ReCon}, but it targets the test execution of a conventional software repository rather than reproducing deep learning failures, explaining its low performance. SWE-Agent~\cite{yang2024swe} neither constructs the execution environment nor the DL-specific contexts and performs the worst according to our experiment.

\looseness=-1
Beyond accuracy, \textsc{ReCon} costs $\approx$33$\times$ less than Codex and $\approx$80$\times$ less than RepGen, with competitive runtime. When controlling for model choice, \textsc{ReCon} with GPT-5.3-Codex achieves a success rate of 86.88\% (139/160) versus Codex's 68.12\% at comparable cost (\$0.3351 versus \$0.4169), and 89.38\% with GPT-5.4 (143/160) versus RepGen's 56.88\% at lower cost (\$0.4024 versus \$1.0017). Through role-based task delegation to agents, \textsc{ReCon} manages context effectively and reproduces more DL bugs with fewer resources, supporting practical adoption.

\looseness=-1
\textbf{Statistical Significance.} We compared \textsc{ReCon} against each of the six baseline techniques using McNemar's test~\cite{mcnemar1947note}. We use $2 \times 2$ contingency tables derived from 160 DL bugs, where each technique produces a binary outcome for each bug (reproduced or non-reproduced). Applying the Benjamini--Hochberg correction~\cite{benjamini1995controlling} for multiple comparisons, we found that all six comparisons remain statistically significant ($q \le 6.22 \times 10^{-3}$), with Haldane--Anscombe adjusted odds ratios~\cite{haldane1956estimation} ranging from 2.13 to 33.29. We also computed a 95\% confidence interval for the difference in success rate between \textsc{ReCon} and Codex. \textsc{ReCon} reproduces 12.51\% more bugs than Codex, with a 95\% CI of 3.28\%--21.47\%.

\vspace{-0.3em}
\begin{tcolorbox}[colback=gray!8,colframe=gray!50,boxrule=0.5pt,arc=2pt,left=4pt,right=4pt,top=3pt,bottom=3pt]
\textbf{Summary of RQ$_1$:} \textsc{ReCon} reproduces 129 of 160 DL bugs (80.63\%), outperforming all six baselines, including Codex (68.12\%) and RepGen (56.88\%), while also achieving the lowest cost (\$0.0126 per bug).
\end{tcolorbox}

\subsection{\textbf{Answering RQ$\mathbf{_2}$} -- Component Contribution}
Table~\ref{tab:rq2_ablation_results} summarizes our ablation analysis. The full system of \textsc{ReCon} reproduces 129 of 160 DL bugs (80.63\%); removing any single agent or design choice degrades its performance substantially, confirming that each of the components of \textsc{ReCon} contributes to its reproduction success.

Removing the environment agent has the largest impact, dropping the reproduction success to 25.62\% (41 bugs). Many DL bugs cannot surface until \textsc{ReCon} reconstructs a compatible runtime, including the required packages, DL framework setup, and software dependencies. Removing the resource agent also reduces the success rate to 33.12\% (53 bugs). A reconstructed sandbox environment could be still be insufficient if it misses important resources such as files, datasets, checkpoints, or shape-compatible inputs that are relevant to the bug. Removing the determinism agent lowers the success rate to 51.25\% (82 bugs), confirming the important role of variability controls in \textsc{ReCon} for reproducing bugs with stochastic or nondeterministic behaviours. On the other hand, removing the planner reduces \textsc{ReCon}'s success rate to 46.25\% (74 bugs). The planning step supplies the target-behaviour hypothesis $H$, retry budgets, and reconstruction plan $P$ that later agents adopt in their tasks. Without these inputs, the agents may confuse runnable execution with evidence of reproduction, enter infinite loops, or work in isolation without coordinating among them. The planner module in \textsc{ReCon} synthesises reproduction scripts leveraging RepGen~\cite{shah2025imitation} when the bug report provides none. Removing this synthesis step reduces our reproduction success to 33.75\%, underscoring its major impact on the downstream agents reconstructing execution context for deep learning bugs.

Our ablation study shows that no single subcomponent within our agents dominates. Within the environment agent, removing dependency resolution hurts more than removing iterative environment repair (i.e, 72 vs 82 bugs reproduced). Within the resource agent, all four subcomponents have comparable effects; removal of any reduces the reproduction success rate to approximately 49\%. Within the determinism agent, removing the nondeterminism assessment is more damaging than removing the stability refinement (i.e., 65 vs 74 bugs reproduced), showing that correctly identifying the sources of nondeterminism is crucial for reproducing DL bugs.

\looseness=-1
Given the reported concerns about LLM-as-a-judge~\cite{he2026llm, crupi2025effectiveness}, we verified \textsc{ReCon}'s reproduction assessment module (Stage~3, Fig.~\ref{fig:mer-workflow}) through independent human verification. Two authors independently examined the execution evidence (Stage~2c, Fig.~\ref{fig:mer-workflow}) for all 160 bugs and labelled each as either \emph{reproduced} or \emph{not reproduced}. They agreed on 152 of 160 bugs (95.0\% agreement; Cohen's $\kappa = 0.804$), indicating substantial agreement~\cite{mchugh2012interrater}. Of these 152 agreements, both annotators labelled 132 bugs as \emph{reproduced} and 20 as \emph{not reproduced}; the remaining eight bugs received conflicting labels. The annotators resolved their disagreements through discussion, classifying four as \emph{reproduced} and four as \emph{not reproduced}, thereby establishing the human verdicts on RECON's reproductions. We then compared the LLM judge's verdicts with the reconciled human verdicts. The ground truth confirmed all 129 bugs that the LLM classified as \emph{reproduced}. Of the 31 bugs the LLM classified as \emph{not reproduced}, human assessment confirmed 24 as \emph{not reproduced} and classified seven as \emph{reproduced}. Thus, the LLM judge aligns substantially (95.63\% accuracy; Cohen's $\kappa = 0.847$) with the human ground truth, with all 129 bugs labelled as \emph{reproduced}, confirmed by human assessment (100\% precision) and seven false negatives. It should be noted that we report \textsc{ReCon}'s performance in the paper using only LLM-based verification.

\begin{table}[t]
\centering
\captionsetup{font=small,skip=3pt}
\caption{Impact of Components on Bug Reproduction}
\label{tab:rq2_ablation_results}
\begingroup
\renewcommand{\arraystretch}{0.86}
\setlength{\aboverulesep}{1pt}
\setlength{\belowrulesep}{1pt}
\resizebox{0.9\columnwidth}{!}{%
\begin{tabular}{lr}
\toprule
\textbf{Configuration} &
\textbf{Success Rate $\uparrow$} \\
\midrule
\textsc{ReCon} & 80.63\% $\pm$ 5.97\% \\
\midrule
w/o Planner & 46.25\% $\pm$ 7.06\% \\
w/o Environment Agent & 25.62\% $\pm$ 6.34\% \\
w/o Resource Agent & 33.12\% $\pm$ 6.87\% \\
w/o Determinism Agent & 51.25\% $\pm$ 7.18\% \\
\midrule
Plan. w/o RepGen Script Synthesis & 33.75\% $\pm$ 7.33\% \\
\midrule
Env. w/o Dependency Resolution & 45.00\% $\pm$ 7.71\% \\
Env. w/o Iterative Environment Repair & 51.25\% $\pm$ 7.12\% \\
\midrule
Res. w/o Constrained Resource Preparation & 49.38\% $\pm$ 7.09\% \\
Res. w/o Resource Reference Extraction & 49.38\% $\pm$ 7.21\% \\
Res. w/o Execution Feedback Refinement & 48.75\% $\pm$ 7.16\% \\
Res. w/o Role Assessment & 48.75\% $\pm$ 7.08\% \\
\midrule
Det. w/o Nondeterminism Assessment & 40.62\% $\pm$ 6.89\% \\
Det. w/o Stability Refinement & 46.25\% $\pm$ 7.02\% \\
\bottomrule
\end{tabular}%
}
\endgroup
\vspace{-1.6em}
\end{table}

\begin{tcolorbox}[colback=gray!8,colframe=gray!50,boxrule=0.5pt,arc=2pt,left=4pt,right=4pt,top=3pt,bottom=3pt]
\textbf{Summary of RQ$_2$:} Every component of \textsc{ReCon} contributes to its bug reproduction success. Removing the environment (25.62\%) or resource agent (33.12\%) degrades performance the most, followed by planning (46.25\%) and determinism control (51.25\%).
\end{tcolorbox}

\vspace{-3.5mm}
\subsection{\textbf{Answering RQ$\mathbf{_3}$} -- Failure Analysis}

The first two authors manually analyzed and annotated 31 bugs that \textsc{ReCon} fails to reproduce. They use a taxonomy of deep learning faults~\cite{humbatova2020taxonomy} and divide these DL bugs into five categories: \textit{API} (20/31, 64.52\%), \textit{Tensor and Input} (6/31, 19.35\%), \textit{GPU} (3/31, 9.68\%), \textit{Model} (1/31, 3.23\%), and \textit{Training} (1/31, 3.23\%). The annotators reached a Cohen's $\kappa$ of 0.827, indicating almost perfect agreement~\cite{mchugh2012interrater}.

According to our analysis, the 20 \textit{API} and 6 \textit{Tensor and Input} failures pose a common challenge. The API bugs stem from API contract violations, version-sensitive API behaviour, and implicit expectations, whereas Tensor and Input bugs require inputs with specific shapes, layouts, value distributions, or numerical properties. Both manifest as \textit{silent} faults that violate the intended semantics and produce an incorrect output without any crash. \textsc{ReCon}'s LLM judge confirms a reproduction by matching the captured evidence (e.g., output, error logs) against the reported behaviour in the hypothesis $H$. For the 26 unreproduced cases, \textsc{ReCon} triggers the faults but does not emit any signal that captures the semantic violations. Furthermore, corresponding bug reports provide no reference value or invariant, making the validation process difficult. Hence, the LLM judge finds no evidence to compare against $H$ and conservatively records the run as unreproduced. Confirming these failures will require output-aware checks such as differential testing, metamorphic relations, numeric-tolerance checks, or contract-aware assertions, which could be a scope for future work. The 3 \textit{GPU} failures demonstrate a strict hardware dependency: they depend on the exact accelerator stack, including CUDA paths, driver behaviour, backend kernels, and CUDA-tied builds, in which the same high-level operation may follow different kernels, scheduling decisions, or numerical paths across devices and driver versions. \textsc{ReCon} could not replicate this stack exactly; determinism controls reduce software-level variation but cannot address hardware-level or kernel-level differences.

\begin{tcolorbox}[colback=gray!8,colframe=gray!50,boxrule=0.5pt,arc=2pt,left=4pt,right=4pt,top=3pt,bottom=3pt]
\textbf{Summary of RQ$_3$:} Of the 31 bugs \textsc{ReCon} could not reproduce, 20 (64.52\%) were \textit{API} faults, 6 (19.35\%) were \textit{Tensor and Input} faults, and 3 (9.68\%) were \textit{GPU} faults. These faults lead to silent failures that are hard to verify, while the \textit{GPU} cases stem from hardware differences that determinism alone cannot fix.
\end{tcolorbox}

\vspace{-0.6em}
\subsection{\textbf{Answering RQ$\mathbf{_4}$} -- Developer Study}

\looseness=-1
\paragraph{Study 1: Manual Reproduction versus ReCON} To determine whether \textsc{ReCon} improves DL bug reproduction in practice, we conducted a controlled developer study with 47 participants: 22 in the control group (i.e., 44 reproduction attempts, performed manually) and 25 in the experimental group (i.e., 50 attempts, using the \textsc{ReCon}-generated sandbox). We conducted an a priori power analysis to check whether the planned sample size could detect meaningful differences between the two settings. The analysis shows that the study has sufficient power (80\% power, $\alpha = 0.05$) to detect large effects: Cohen's $d \geq 0.84$ (Cliff's $\delta \geq 0.45$) for continuous measures (e.g., reproduction time), and Cohen's $h \geq 0.58$ for success rates. These thresholds are determined by the sample size and the target power, not the observed results. They 
align with effect sizes commonly reported in software engineering tool evaluation 
and are suitable for identifying meaningful differences in bug reproduction outcomes~\cite{kampenes2007systematic, de2019evolution}.

The experimental group succeeded in 48 of 50 reproduction attempts (96.00\%) versus 26 of 44 (59.09\%) for the control group, indicating an improvement of 36.91\% (95\% CI: 20.65--51.87). Since reproduction success is binary, we analyzed it using a $2 \times 2$ contingency table, with study group as rows and reproduction outcome as columns. A $\chi^2$ test of independence on this table confirms that the success rate differs significantly between the two groups ($p = 1.28 \times 10^{-5}$). The sandbox also helped participants reason about the failure: one experimental participant noted that \emph{``the sandbox ran cleanly and the final logs clearly matched the expected failure''}, whereas a control participant remained uncertain, reporting that \emph{``the instructions were not enough for my local setup; I could not confirm whether the issue was reproduced''}. Using the sandbox, the participants also saved reproduction time significantly. The experimental group required an average of 16.24 minutes, compared with 47.59 minutes for the control group, corresponding to a mean saving of 31.35 minutes per bug. A Mann-Whitney $U$ test confirms that the time distributions differ significantly between the two groups ($p = 1.68 \times 10^{-16}$), with a very large effect size (Cliff's $\delta = 0.99$).

\begin{figure}[!tb]
    \centering
    \captionsetup{size=footnotesize}
\includegraphics[
  width=0.8\columnwidth,
  trim={13bp 13bp 13bp 7bp},
  clip
]{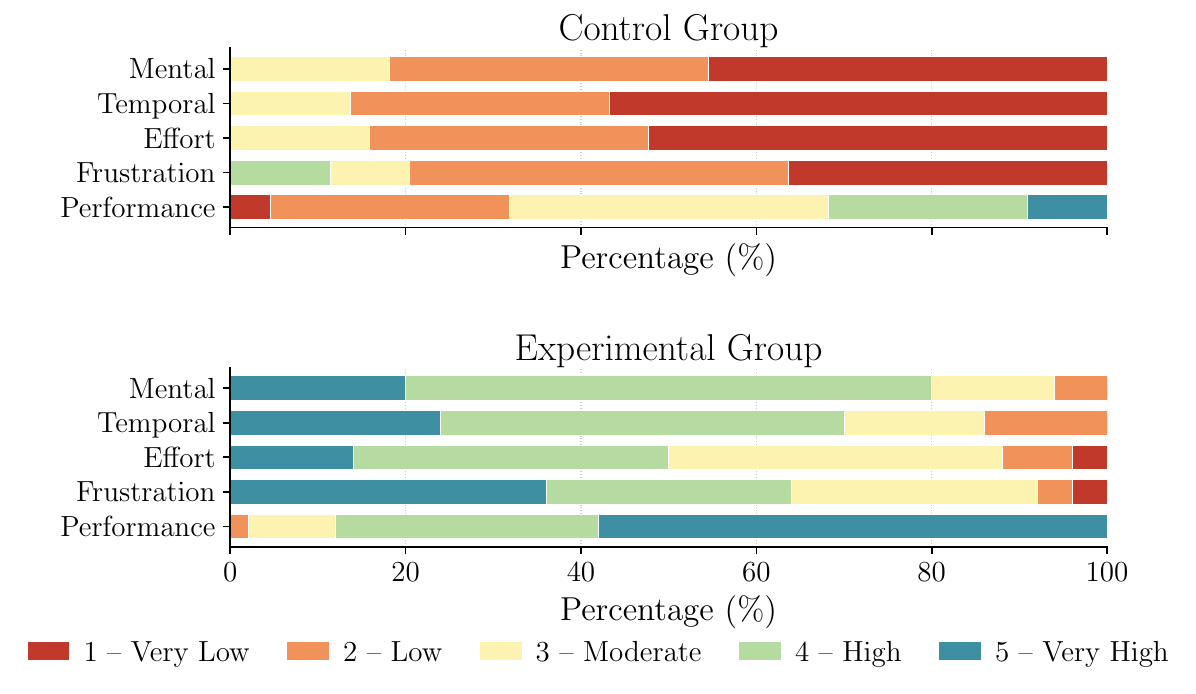}   

    \vspace{-0.3em}
    \caption{Developer Study Results}
    \label{fig:nasatlx}
    \vspace{-2em}
\end{figure}

\looseness=-1
We also assessed participants' cognitive load using NASA-TLX metrics (Fig.~\ref{fig:nasatlx}). The experimental group reported lower workload across all dimensions: mental demand decreased from 4.27 to 2.06, temporal demand from 4.43 to 2.20, effort from 4.36 to 2.52, and frustration from 4.05 to 2.12, while perceived performance increased from 3.05 to 4.44. All differences were statistically significant under the Mann-Whitney $U$ test ($p \leq 2.05 \times 10^{-9}$), indicating that \textsc{ReCon}'s sandbox reduced participants' perceived workload while improving their confidence in reproduction. Participants also rated the constructed sandbox positively in practice, giving it high ratings for overall effectiveness (4.44/5), ease of reuse (4.36/5), and usefulness in diagnosing failures (4.24/5). All 25 participants reported that \textsc{ReCon} helped them reduce setup time, and 24 of 25 stated that they would use a similar solution in practice.

\paragraph{Study 2: ReCON vs.\ Codex}

\looseness=-1
We conducted a 
crossover study involving 24 participants to compare ReCon with Codex. Each participant attempted
to reproduce six DL bugs 
using both tools, yielding 144 attempts per tool.

\looseness=-1
With \textsc{ReCon}, participants succeeded in $137/144$ attempts ($95.14\%$), compared to $124/144$ attempts ($86.11\%$) using Codex, an increase of $9.03$\% ($95\%$ CI: $4.17$--$13.89$). We also compared each participant's number of successful reproductions across two tools using a Wilcoxon signed-rank test, reporting a significant difference ($p=0.0047$). One participant explained that \textsc{ReCon}'s \emph{``staged workflow reduced uncertainty about which step should come next.''} A participant using Codex reported, \emph{``I retained some doubt about how directly the result supported the report.''} On average, participants spent $16.66$ minutes per bug with \textsc{ReCon} and $23.99$ minutes per bug with Codex, indicating a saving of $7.33$ minutes per bug ($95\%$ CI: $6.23$--$8.45$ minutes). These time measurements include setup, tool execution, participant interventions, and verification across all attempts. A Wilcoxon signed-rank test on participants' mean times confirmed that this saving was statistically significant ($p<0.0001$). 

\looseness=-1
To assess ordering and learning effects, we compared each tool's performance when used first and second. For each bug, 12 participants used Codex first and 12 used \textsc{ReCon} first. Codex required $24.74$ minutes when used first versus $23.23$ minutes when used second (Holm-adjusted $p=0.1480$), while \textsc{ReCon} required $16.61$ versus $16.70$ minutes, respectively ($p=1.000$). Similarly, success rates when used first versus second were $83.33\%$ versus $88.89\%$ for Codex ($p=0.9519$) and $94.44\%$ versus $95.83\%$ for \textsc{ReCon} ($p=1.000$). Thus, we found no significant evidence suggesting that ordering or learning effects influenced either tool's performance.

\looseness=-1
The NASA-TLX-style ratings showed comparable mental demand for \textsc{ReCon} and Codex ($2.75$ vs.\ $2.85$). The ratings were also comparable for physical demand ($1.21$ vs.\ $1.26$) and temporal demand ($2.70$ vs.\ $2.85$). Wilcoxon signed-rank tests found no significant paired differences after Holm adjustment (adjusted $p>0.05$). However, participants reported lower effort ($2.56$ vs.\ $3.22$), lower frustration ($2.11$ vs.\ $3.45$), and higher perceived performance ($4.31$ vs.\ $3.84$) with \textsc{ReCon}. All three differences remained significant after Holm adjustment (adjusted $p<0.001$). One participant described their experience with Codex as follows: \emph{``I still carried the burden of deciding whether the final output was sufficient.''} In contrast, a participant using \textsc{ReCon} stated, \emph{``ReCon kept the objective visible.''} Overall, 21 participants ($87.50\%$) preferred \textsc{ReCon}, two ($8.33\%$) preferred Codex, and one ($4.17\%$) expressed no preference. In summary, \textsc{ReCon} helped participants reproduce more DL bugs with less time, effort, and frustration, and its structured workflow was appreciated by them.

\begin{tcolorbox}[colback=gray!8,colframe=gray!50,boxrule=0.5pt,arc=2pt,left=4pt,right=4pt,top=3pt,bottom=3pt]
\textbf{Summary of RQ$_4$:} \textsc{ReCon} substantially improves DL bug reproduction in practice: developers reproduce more bugs with less time and effort than with manual reproduction or Codex. 96\% of the developers would adopt \textsc{ReCON} and 87.5\% of the developers prefer \textsc{ReCON} over Codex.
\end{tcolorbox}

\vspace{-0.4em}
\section{Threats to Validity}

Threats to \textit{internal validity} relate to implementation errors and experimental bias. Baseline replication and configuration could be a source of this threat. To mitigate this, we used authors' replication packages when available and evaluated all baselines using the same benchmark, timeout policy, and verification protocol. DL nondeterminism may also influence results. We reduced this threat by implementing variability controls (e.g., \textit{libdeterminism}), although hardware-level variability cannot be eliminated completely. Threats to \textit{construct validity} concern the rigour of our evaluation. We used a strict verification protocol requiring the crash bugs to match the reported error type and execution context, and the silent bugs to match reported outputs within a 1\% margin~\cite{shah2025imitation}. We also constrained LLM reasoning to a set of tasks and reached any conclusion using execution logs, traces, installation checks, and repeated executions. Parts of the developer study measures were self-reported, but they were also supported by \textsc{ReCon}'s timestamped logs. Threats to \textit{external validity} relate to generalizability of findings. Our benchmark contains 160 reproducible DL bugs from 65 GitHub repositories but may underrepresent bugs involving private datasets, proprietary models, cloud services, rare hardware, or distributed training. Consequently, our findings primarily apply to repository-level Python DL bugs. We have released our replication package~\cite{replicationpackage} to support the reproducibility of our findings.

\vspace{-0.3em}
\section{Related Work}
\label{sec:related-work}

\looseness=-1
Traditional techniques for bug reproduction attempt to synthesize the steps to reproduce (S2R) a reported bug by employing various methods such as GUI testing, program analysis, natural language processing, and LLM inferences~\cite{zhao2022recdroid+, feng2024prompting, kang2023large, wang2024feedback, wang2024aegis, ahmed2025otter}. These techniques assume deterministic execution and a clear oracle, such as a crash or exception. Neither assumption holds for DL bugs: many manifest as accuracy degradation, unstable loss, or NaN values rather than explicit errors~\cite{islamfse19, humbatova2020taxonomy, defects4ml}. A complementary line of work automates environment construction for conventional software systems. Repo2Run~\cite{hu2026repo2run} infers installation steps and synthesizes Dockerfiles, while ExecutionAgent~\cite{bouzenia2025executionagent} iterates over errors until a software repository becomes executable. Like \textsc{ReCon}, these techniques also construct execution environments, but they focus on testing a conventional software system, rather than reproducing or exposing a reported DL failure. RepGen~\cite{shah2025imitation} is the closest prior work: it is DL-specific and synthesizes a reproduction script from the bug report using DL-specific repository context and code execution feedback. The script alone, however, is necessary but not sufficient. RepGen assumes that the surrounding environment, data, and runtime are already in place, and fails to reproduce the bugs when the required framework versions or data files are missing, or the execution is nondeterministic~\cite{shah2025imitation, shah2025towards}.

In contrast, \textsc{ReCon} reframes DL bug reproduction as execution-context reconstruction through three innovations: (a) \textit{sandbox construction}, 
delivering a sandbox equipped with the required frameworks, platforms, and the reproduction script; (b) \textit{resource reconstruction}, 
preserving failure-triggering resource structures or values; 
and (c) \textit{nondeterminism control}, 
mitigating context-specific variabilities for consistent bug reproduction. Together, these innovations use a shared failure hypothesis and execution evidence to reconstruct repeatable failure conditions. To the best of our knowledge, no existing work provides such a comprehensive solution to support reproducing deep learning bugs, making our work \emph{novel}.

\vspace{-0.4em}
\section{Conclusion and Future Work}
\label{sec:conclusion}

\looseness=-1
Deep Learning (DL) bugs are difficult to reproduce because of their dependence on the broader execution context surrounding the trained models
and their
inherent non-determinism. 
In this paper, we present \textsc{ReCon}, a multi-agent approach that reproduces DL bugs by reconstructing complete execution context, provisioning the required resources, and implementing execution variability controls. From 160 real-world DL bugs, \textsc{ReCon} reproduced 129 bugs (80.63\%), outperforming six baseline techniques. An ablation study shows that each component contributes to performance. Across two controlled developer studies, \textsc{ReCon} improved reproduction success, time, and workload in comparison with manual reproduction and Codex. Future work could strengthen \textsc{ReCon}'s semantic checks for silent bugs and variability controls for hardware-dependent failures. Its sandbox evidence could also support repair validation, failure-informed testing, benchmark construction, and agent-specific bug reproduction.

\balance
\bibliographystyle{IEEEtran}
\bibliography{main}

@String{Computing = "Computing" }

@String{Psychometrika = "Psychometrika" }

@String{Academic = "Academic Press" }

@String{Springer = "Springer-Verlag" }

@article{shah2025towards,
  title={Towards enhancing the reproducibility of deep learning bugs: an empirical study},
  author={Shah, Mehil B and Rahman, Mohammad Masudur and Khomh, Foutse},
  journal={Empirical Software Engineering},
  volume={30},
  number={1},
  pages={23},
  year={2025},
  publisher={Springer}
}

@article{grigorescu2020survey,
  title={A survey of deep learning techniques for autonomous driving},
  author={Grigorescu, Sorin and Trasnea, Bogdan and Cocias, Tiberiu and Macesanu, Gigel},
  journal={Journal of field robotics},
  volume={37},
  number={3},
  pages={362--386},
  year={2020},
  publisher={Wiley Online Library}
}

@inproceedings{mahbub2024predicting,
  title={Predicting line-level defects by capturing code contexts with hierarchical transformers},
  author={Mahbub, Parvez and Rahman, Mohammad Masudur},
  booktitle={2024 IEEE International Conference on Software Analysis, Evolution and Reengineering (SANER)},
  pages={308--319},
  year={2024},
  organization={IEEE}
}

@inproceedings{mahbub2023explaining,
  title={Explaining software bugs leveraging code structures in neural machine translation},
  author={Mahbub, Parvez and Shuvo, Ohiduzzaman and Rahman, Mohammad Masudur},
  booktitle={2023 IEEE/ACM 45th International Conference on Software Engineering (ICSE)},
  pages={640--652},
  year={2023},
  organization={IEEE}
}

@inproceedings{tensorflowprogrambugs,
  title={An empirical study on tensorflow program bugs},
  author={Zhang, Yuhao and Chen, Yifan and Cheung, Shing-Chi and Xiong, Yingfei and Zhang, Lu},
  booktitle={Proceedings of the 27th ACM SIGSOFT international symposium on software testing and analysis},
  pages={129--140},
  year={2018}
}

@inproceedings{islamfse19,
  title={A comprehensive study on deep learning bug characteristics},
  author={Islam, Md Johirul and Nguyen, Giang and Pan, Rangeet and Rajan, Hridesh},
  booktitle={Proceedings of the 2019 27th ACM joint meeting on european software engineering conference and symposium on the foundations of software engineering},
  pages={510--520},
  year={2019}
}

@article{defects4ml,
author = {Morovati, Mohammad Mehdi and Nikanjam, Amin and Khomh, Foutse and Jiang, Zhen Ming (Jack)},
title = {Bugs in Machine Learning-Based Systems: A Faultload Benchmark},
year = {2023},
issue_date = {May 2023},
publisher = {Kluwer Academic Publishers},
address = {USA},
volume = {28},
number = {3},
issn = {1382-3256},
url = {https://doi.org/10.1007/s10664-023-10291-1},
doi = {10.1007/s10664-023-10291-1},
journal = {Empirical Softw. Engg.},
month = {apr},
numpages = {33}
}

@inproceedings{humbatova2020taxonomy,
  title={Taxonomy of real faults in deep learning systems},
  author={Humbatova, Nargiz and Jahangirova, Gunel and Bavota, Gabriele and Riccio, Vincenzo and Stocco, Andrea and Tonella, Paolo},
  booktitle={Proceedings of the ACM/IEEE 42nd international conference on software engineering},
  pages={1110--1121},
  year={2020}
}

@article{shah2024towards,
  title={Towards understanding the impact of data bugs on deep learning models in software engineering},
  author={Shah, Mehil B and Rahman, Mohammad Masudur and Khomh, Foutse},
  journal={Empirical Software Engineering},
  volume={30},
  number={6},
  pages={168},
  year={2025},
  publisher={Springer}
}

@inproceedings{feng2024prompting,
  title={Prompting is all you need: Automated android bug replay with large language models},
  author={Feng, Sidong and Chen, Chunyang},
  booktitle={Proceedings of the 46th IEEE/ACM International Conference on Software Engineering},
  pages={1--13},
  year={2024}
}

@inproceedings{pham2020problems,
  title={Problems and opportunities in training deep learning software systems: An analysis of variance},
  author={Pham, Hung Viet and Qian, Shangshu and Wang, Jiannan and Lutellier, Thibaud and Rosenthal, Jonathan and Tan, Lin and Yu, Yaoliang and Nagappan, Nachiappan},
  booktitle={Proceedings of the 35th IEEE/ACM international conference on automated software engineering},
  pages={771--783},
  year={2020}
}

@inproceedings{wang2024aegis,
  title={Aegis: An agent-based framework for bug reproduction from issue descriptions},
  author={Wang, Xinchen and Gao, Pengfei and Meng, Xiangxin and Peng, Chao and Hu, Ruida and Lin, Yun and Gao, Cuiyun},
  booktitle={Proceedings of the 33rd ACM International Conference on the Foundations of Software Engineering},
  pages={331--342},
  year={2025}
}

@article{med1,
  title={Deep learning in medical image analysis},
  author={Shen, Dinggang and Wu, Guorong and Suk, Heung-Il},
  journal={Annual review of biomedical engineering},
  volume={19},
  pages={221--248},
  year={2017},
  publisher={Annual Reviews}
}

@article{fin1,
  title={Credit risk analysis using machine and deep learning models},
  author={Addo, Peter Martey and Guegan, Dominique and Hassani, Bertrand},
  journal={Risks},
  volume={6},
  number={2},
  pages={38},
  year={2018},
  publisher={Multidisciplinary Digital Publishing Institute}
}

@inproceedings{kang2023large,
  title={Large language models are few-shot testers: Exploring llm-based general bug reproduction},
  author={Kang, Sungmin and Yoon, Juyeon and Yoo, Shin},
  booktitle={2023 IEEE/ACM 45th International Conference on Software Engineering (ICSE)},
  pages={2312--2323},
  year={2023},
  organization={IEEE}
}

@inproceedings{wang2024feedback,
  title={Feedback-driven automated whole bug report reproduction for android apps},
  author={Wang, Dingbang and Zhao, Yu and Feng, Sidong and Zhang, Zhaoxu and Halfond, William GJ and Chen, Chunyang and Sun, Xiaoxia and Shi, Jiangfan and Yu, Tingting},
  booktitle={Proceedings of the 33rd ACM SIGSOFT International Symposium on Software Testing and Analysis},
  pages={1048--1060},
  year={2024}
}

@article{zhao2022recdroid+,
  title={Recdroid+: Automated end-to-end crash reproduction from bug reports for android apps},
  author={Zhao, Yu and Su, Ting and Liu, Yang and Zheng, Wei and Wu, Xiaoxue and Kavuluru, Ramakanth and Halfond, William GJ and Yu, Tingting},
  journal={ACM Transactions on Software Engineering and Methodology (TOSEM)},
  volume={31},
  number={3},
  pages={1--33},
  year={2022},
  publisher={ACM New York, NY}
}

@misc{replicationpackage,
    year = {2026},
    month = {June},
    publisher = {Zenodo},
    title = {Replication Package for ReCon},
    url = {zenodo.org/records/24329323},
    author = {Anonymous}
}

@article{jahan2025towards,
  title={Towards understanding the challenges of bug localization in deep learning systems},
  author={Jahan, Sigma and B. Shah, Mehil and Masudur Rahman, Mohammad},
  journal={Empirical Software Engineering},
  volume={30},
  number={6},
  pages={156},
  year={2025},
  publisher={Springer}
}

@article{morovati2024bug,
  title={Bug characterization in machine learning-based systems},
  author={Morovati, Mohammad Mehdi and Nikanjam, Amin and Tambon, Florian and Khomh, Foutse and Jiang, Zhen Ming},
  journal={Empirical Software Engineering},
  volume={29},
  number={1},
  pages={14},
  year={2024},
  publisher={Springer}
}

@article{de2019evolution,
  title={Evolution of statistical analysis in empirical software engineering research: Current state and steps forward},
  author={de Oliveira Neto, Francisco Gomes and Torkar, Richard and Feldt, Robert and Gren, Lucas and Furia, Carlo A and Huang, Ziwei},
  journal={Journal of Systems and Software},
  volume={156},
  pages={246--267},
  year={2019},
  publisher={Elsevier}
}

@article{kampenes2007systematic,
  title={A systematic review of effect size in software engineering experiments},
  author={Kampenes, Vigdis By and Dyb{\aa}, Tore and Hannay, Jo E and Sj{\o}berg, Dag IK},
  journal={Information and Software Technology},
  volume={49},
  number={11-12},
  pages={1073--1086},
  year={2007},
  publisher={Elsevier}
}

@inproceedings{ahmed2025otter,
author = {Ahmed, Toufique and Ganhotra, Jatin and Pan, Rangeet and Shinnar, Avraham and Sinha, Saurabh and Hirzel, Martin},
title = {Otter: generating tests from issues to validate SWE patches},
year = {2025},
publisher = {JMLR.org},
booktitle = {Proceedings of the 42nd International Conference on Machine Learning},
articleno = {30},
numpages = {20},
location = {Vancouver, Canada},
series = {ICML'25}
}

@inproceedings{naziri2025bugsindlls,
  title={BugsInDLLs: A Database of Reproducible Bugs in Deep Learning Libraries to Enable Systematic Evaluation of Testing Techniques},
  author={Naziri, MM Abid and Singh, Aman Kumar and Wu, Benjamin and Qin, Feiran and Dutta, Saikat and d'Amorim, Marcelo},
  booktitle={Proceedings of the 34th ACM SIGSOFT International Symposium on Software Testing and Analysis},
  pages={61--65},
  year={2025}
}

@article{mchugh2012interrater,
  title={Interrater reliability: the kappa statistic},
  author={McHugh, Mary L},
  journal={Biochemia medica},
  volume={22},
  number={3},
  pages={276--282},
  year={2012},
  publisher={Hrvatsko dru{\v{s}}tvo za medicinsku biokemiju i laboratorijsku medicinu}
}

@article{mcnemar1947note,
  title={Note on the sampling error of the difference between correlated proportions or percentages},
  author={McNemar, Quinn},
  journal={Psychometrika},
  volume={12},
  number={2},
  pages={153--157},
  year={1947},
  publisher={Springer-Verlag}
}

@article{benjamini1995controlling,
  title={Controlling the false discovery rate: a practical and powerful approach to multiple testing},
  author={Benjamini, Yoav and Hochberg, Yosef},
  journal={Journal of the Royal statistical society: series B (Methodological)},
  volume={57},
  number={1},
  pages={289--300},
  year={1995},
  publisher={Wiley Online Library}
}

@article{haldane1956estimation,
  title={The estimation and significance of the logarithm of a ratio of frequencies},
  author={Haldane, JB},
  journal={Annals of human genetics},
  volume={20},
  number={4},
  pages={309--311},
  year={1956}
}

@article{shah2025imitation,
  title={Imitation Game: Reproducing Deep Learning Bugs Leveraging an Intelligent Agent},
  author={Shah, Mehil B and Rahman, Mohammad Masudur and Khomh, Foutse},
  journal={arXiv preprint arXiv:2512.14990},
  year={2025},
  note={}
}

@misc{marketsandmarkets2025deep,
  author       = {{MarketsandMarkets}},
  title        = {{Deep Learning Market by Offering, Application, End-use Industry and Region: Global Forecast to 2035}},
  year         = {2025},
  howpublished = {\url{https://www.marketsandmarkets.com/Market-Reports/deep-learning-market-107369271.html}},
  note         = {Accessed: 2026-06-01}
}

@article{patzlaff2025wake,
  author  = {Patzlaff, Glen},
  title   = {The \$2.9 Billion Wake-Up Call: What the AI Incident Database Reveals About Liability},
  journal = {Medium},
  year    = {2025},
  url     = {https://medium.com/@glenpatzlaff/the-2-9-billion-wake-up-call-what-the-ai-incident-database-reveals-about-liability-and-how-we-063296100221}
}

@article{hu2026repo2run,
  title={Repo2run: Automated building executable environment for code repository at scale},
  author={Hu, Ruida and Peng, Chao and Xu, Junjielong and Gao, Cuiyun},
  journal={Advances in Neural Information Processing Systems},
  volume={38},
  pages={32679--32718},
  year={2026}
}

@article{yang2024swe,
  title={Swe-agent: Agent-computer interfaces enable automated software engineering},
  author={Yang, John and Jimenez, Carlos E and Wettig, Alexander and Lieret, Kilian and Yao, Shunyu and Narasimhan, Karthik and Press, Ofir},
  journal={Advances in Neural Information Processing Systems},
  volume={37},
  pages={50528--50652},
  year={2024}
}

@online{openai_codex,
  author  = {{OpenAI}},
  title   = {Codex},
  url     = {https://openai.com/codex/},
  year    = {2026},
  note    = {Accessed: 2026-06-05}
}

@article{cotroneo2016bugs,
  title={How do bugs surface? A comprehensive study on the characteristics of software bugs manifestation},
  author={Cotroneo, Domenico and Pietrantuono, Roberto and Russo, Stefano and Trivedi, Kishor},
  journal={Journal of Systems and Software},
  volume={113},
  pages={27--43},
  year={2016},
  publisher={Elsevier}
}

@inproceedings{kochhar2016practitioners,
  title={Practitioners' expectations on automated fault localization},
  author={Kochhar, Pavneet Singh and Xia, Xin and Lo, David and Li, Shanping},
  booktitle={Proceedings of the 25th international symposium on software testing and analysis},
  pages={165--176},
  year={2016}
}

@inproceedings{bettenburg2008makes,
  title={What makes a good bug report?},
  author={Bettenburg, Nicolas and Just, Sascha and Schr{\"o}ter, Adrian and Weiss, Cathrin and Premraj, Rahul and Zimmermann, Thomas},
  booktitle={Proceedings of the 16th ACM SIGSOFT International Symposium on Foundations of software engineering},
  pages={308--318},
  year={2008}
}

@misc{openai2026gpt54,
  author       = {{OpenAI}},
  title        = {Introducing {GPT-5.4}},
  year         = {2026},
  month        = {March 5,},
  howpublished = {\url{https://openai.com/index/introducing-gpt-5-4/}},
  note         = {Accessed: 2026-06-13}
}

@online{safetensors_issue492,
  author  = {{David Wehr}},
  title   = {Issue \#492},
  year    = {2024},
  url     = {https://github.com/safetensors/safetensors/issues/492},
  urldate = {2026-06-18}
}

@techreport{nhtsa2024autopilot,
  author      = {{National Highway Traffic Safety Administration}},
  title       = {Investigation {EA22-002}: Tesla Autopilot --- Closing Resolution Report},
  institution = {Office of Defects Investigation, U.S. Department of Transportation},
  year        = {2024},
  month       = apr,
  number      = {EA22-002},
  note        = {Identified 467 crashes, 54 injuries, and 14 fatalities involving Autopilot},
  url         = {https://static.nhtsa.gov/odi/inv/2022/INCLA-EA22002-14498.pdf}
}

@online{pipresolver,
  author    = {{pip developers}},
  title     = {Dependency Resolution in pip},
  url       = {https://pip.pypa.io/en/stable/topics/dependency-resolution/},
  version   = {26.1.2},
  year      = {2026},
  note      = {Accessed: 2026-06-24}
}

@inproceedings{horton2019dockerizeme,
  title={Dockerizeme: Automatic inference of environment dependencies for python code snippets},
  author={Horton, Eric and Parnin, Chris},
  booktitle={2019 IEEE/ACM 41st International Conference on Software Engineering (ICSE)},
  pages={328--338},
  year={2019},
  organization={IEEE}
}

@inproceedings{cheng2022conflict,
  title     = {Conflict-Aware Inference of Python Compatible Runtime Environments with Domain Knowledge Graph},
  author    = {Cheng, Wei and Zhu, Xiangrong and Hu, Wei},
  booktitle = {Proceedings of the 44th International Conference on Software Engineering (ICSE)},
  pages     = {451--461},
  year      = {2022},
  doi       = {10.1145/3510003.3510078}
}

@inproceedings{wang2020watchman,
  title     = {Watchman: Monitoring Dependency Conflicts for Python Library Ecosystem},
  author    = {Wang, Ying and Wen, Ming and Liu, Yepang and Wang, Yibo and Li, Zhenming and Wang, Chao and Yu, Hai and Cheung, Shing-Chi and Xu, Chang and Zhu, Zhiliang},
  booktitle = {Proceedings of the 42nd International Conference on Software Engineering (ICSE)},
  pages     = {125--135},
  year      = {2020},
  doi       = {10.1145/3377811.3380426}
}

@article{bouzenia2025executionagent,
  title={You name it, i run it: An llm agent to execute tests of arbitrary projects},
  author={Bouzenia, Islem and Pradel, Michael},
  journal={Proceedings of the ACM on Software Engineering},
  volume={2},
  number={ISSTA},
  pages={1054--1076},
  year={2025},
  publisher={ACM New York, NY, USA}
}

@inproceedings{pllm2025,
  title={The Last Dependency Crusade: Solving Python Dependency Conflicts with LLMs},
  author={Bartlett, Antony and Liem, Cynthia and Panichella, Annibale},
  booktitle={2025 40th IEEE/ACM International Conference on Automated Software Engineering Workshops (ASEW)},
  pages={66--73},
  year={2025},
  organization={IEEE}
}

@inproceedings{mukherjee2021pydfix,
  author    = {Mukherjee, Suchita and Almanza, Abigail and Rubio-Gonz{\'a}lez, Cindy},
  title     = {Fixing Dependency Errors for Python Build Reproducibility},
  booktitle = {Proceedings of the 30th ACM SIGSOFT International Symposium on Software Testing and Analysis (ISSTA)},
  pages     = {439--451},
  year      = {2021},
  doi       = {10.1145/3460319.3464797}
}

@inproceedings{huang2023dependency,
  author    = {Huang, Kaifeng and Chen, Bihuan and Wu, Susheng and Cao, Junming and Ma, Lei and Peng, Xin},
  title     = {Demystifying Dependency Bugs in Deep Learning Stack},
  booktitle = {Proceedings of the 31st ACM Joint European Software Engineering Conference and Symposium on the Foundations of Software Engineering (ESEC/FSE)},
  pages     = {450--462},
  year      = {2023},
  doi       = {10.1145/3611643.3616325}
}

@inproceedings{chirigati2016reprozip,
  title={Reprozip: Computational reproducibility with ease},
  author={Chirigati, Fernando and Rampin, R{\'e}mi and Shasha, Dennis and Freire, Juliana},
  booktitle={Proceedings of the 2016 international conference on management of data},
  pages={2085--2088},
  year={2016}
}

@inproceedings{chen2022towards,
  title={Towards training reproducible deep learning models},
  author={Chen, Boyuan and Wen, Mingzhi and Shi, Yong and Lin, Dayi and Rajbahadur, Gopi Krishnan and Jiang, Zhen Ming},
  booktitle={Proceedings of the 44th international conference on software engineering},
  pages={2202--2214},
  year={2022}
}

@article{schlegel2023management,
  title={Management of machine learning lifecycle artifacts: A survey},
  author={Schlegel, Marius and Sattler, Kai-Uwe},
  journal={ACM SIGMOD Record},
  volume={51},
  number={4},
  pages={18--35},
  year={2023},
  publisher={ACM New York, NY, USA}
}

@article{siddiq2025large,
  title={Large Language Models for Software Engineering: A Reproducibility Crisis},
  author={Siddiq, Mohammed Latif and Islam-Gomes, Arvin and Sekerak, Natalie and Santos, Joanna},
  journal={arXiv preprint arXiv:2512.00651},
  year={2025}
}

@inproceedings{chen2025steering,
  title={Steering large language models between code execution and textual reasoning},
  author={Chen, Yongchao and Jhamtani, Harsh and Sharma, Srinagesh and Fan, Chuchu and Wang, Chi},
  booktitle={International Conference on Learning Representations},
  volume={2025},
  pages={99676--99707},
  year={2025}
}

@article{madaan2023self,
  title={Self-refine: Iterative refinement with self-feedback},
  author={Madaan, Aman and Tandon, Niket and Gupta, Prakhar and Hallinan, Skyler and Gao, Luyu and Wiegreffe, Sarah and Alon, Uri and Dziri, Nouha and Prabhumoye, Shrimai and Yang, Yiming and others},
  journal={Advances in neural information processing systems},
  volume={36},
  pages={46534--46594},
  year={2023}
}

@article{xu2015systems,
  title={Systems approaches to tackling configuration errors: A survey},
  author={Xu, Tianyin and Zhou, Yuanyuan},
  journal={ACM Computing Surveys (CSUR)},
  volume={47},
  number={4},
  pages={1--41},
  year={2015},
  publisher={ACM New York, NY, USA}
}

@article{cesarano2026grand,
  title={The Grand Software Supply Chain of AI Systems},
  author={Cesarano, Carmine and Monperrus, Martin},
  journal={arXiv preprint arXiv:2604.27781},
  year={2026}
}

@article{srivastava2024optimistic,
  title={Optimistic verifiable training by controlling hardware nondeterminism},
  author={Srivastava, Megha and Arora, Simran and Boneh, Dan},
  journal={Advances in Neural Information Processing Systems},
  volume={37},
  pages={95639--95661},
  year={2024}
}

@misc{langgraph,
  author       = {LangChain},
  title        = {LangGraph},
  howpublished = {\url{https://www.langchain.com/langgraph}},
  note         = {Agent orchestration framework for building reliable AI agents. Accessed: 2026-06-25},
  year         = {2026}
}

@inproceedings{mondal2019can,
  title={Can issues reported at stack overflow questions be reproduced? an exploratory study},
  author={Mondal, Saikat and Rahman, Mohammad Masudur and Roy, Chanchal K},
  booktitle={2019 IEEE/ACM 16th International Conference on Mining Software Repositories (MSR)},
  pages={479--489},
  year={2019},
  organization={IEEE}
}

@inproceedings{jimenez2024swe,
  title={Swe-bench: Can language models resolve real-world github issues?},
  author={Jimenez, Carlos E and Yang, John and Wettig, Alexander and Yao, Shunyu and Pei, Kexin and Press, Ofir and Narasimhan, Karthik},
  booktitle={International Conference on Learning Representations},
  volume={2024},
  pages={54107--54157},
  year={2024}
}

@article{nagarajan2018impact,
  author  = {Nagarajan, Prabhat and Warnell, Garrett and Stone, Peter},
  title   = {Deterministic Implementations for Reproducibility in Deep Reinforcement Learning},
  journal = {arXiv preprint arXiv:1809.05676},
  year    = {2018},
  note    = {(Accepted at the Reproducibility in Machine Learning (RML) Workshop at ICML 2018)}
}

@misc{langsmith,
  author       = {{LangChain}},
  title        = {{LangSmith}},
  howpublished = {\url{https://www.langchain.com/langsmith/observability}},
    note         = {Observability and tracing platform for LLM applications. Accessed: 2026-06-23}
}

@article{wang2025can,
  title={Can llms replace human evaluators? an empirical study of llm-as-a-judge in software engineering},
  author={Wang, Ruiqi and Guo, Jiyu and Gao, Cuiyun and Fan, Guodong and Chong, Chun Yong and Xia, Xin},
  journal={Proceedings of the ACM on Software Engineering},
  volume={2},
  number={ISSTA},
  pages={1955--1977},
  year={2025},
  publisher={ACM New York, NY, USA}
}

@article{he2026llm,
  title={Llm-as-a-judge for software engineering: Literature review, vision, and the road ahead},
  author={He, Junda and Shi, Jieke and Zhuo, Terry Yue and Treude, Christoph and Sun, Jiamou and Xing, Zhenchang and Du, Xiaoning and Lo, David},
  journal={ACM Transactions on Software Engineering and Methodology},
  year={2026},
  publisher={ACM New York, NY}
}

@inproceedings{ahmed2025can,
  title={Can LLMs replace manual annotation of software engineering artifacts?},
  author={Ahmed, Toufique and Devanbu, Premkumar and Treude, Christoph and Pradel, Michael},
  booktitle={2025 IEEE/ACM 22nd International Conference on Mining Software Repositories (MSR)},
  pages={526--538},
  year={2025},
  organization={IEEE}
}

@misc{openai2026gpt53codex,
  author       = {{OpenAI}},
  title        = {Introducing GPT-5.3-Codex},
  year         = {2026},
  howpublished = {\url{https://openai.com/index/introducing-gpt-5-3-codex/}},
  note         = {Accessed: 2026-06-19}
}

@article{crupi2025effectiveness,
  title={On the Effectiveness of LLM-as-a-judge for Code Generation and Summarization},
  author={Crupi, Giuseppe and Tufano, Rosalia and Velasco, Alejandro and Mastropaolo, Antonio and Poshyvanyk, Denys and Bavota, Gabriele},
  journal={IEEE Transactions on Software Engineering},
  year={2025},
  publisher={IEEE}
}

@article{zhu2025llm,
  title={Where llm agents fail and how they can learn from failures},
  author={Zhu, Kunlun and Liu, Zijia and Li, Bingxuan and Tian, Muxin and Yang, Yingxuan and Zhang, Jiaxun and Han, Pengrui and Xie, Qipeng and Cui, Fuyang and Zhang, Weijia and others},
  journal={arXiv preprint arXiv:2509.25370},
  year={2025}
}

@article{deng2025swe,
  title={Swe-bench pro: Can ai agents solve long-horizon software engineering tasks?},
  author={Deng, Xiang and Da, Jeff and Pan, Edwin and He, Yannis Yiming and Ide, Charles and Garg, Kanak and Lauffer, Niklas and Park, Andrew and Pasari, Nitin and Rane, Chetan and others},
  journal={arXiv preprint arXiv:2509.16941},
  year={2025}
}

@article{vegas2016crossover,
  author  = {Vegas, Sira and Apa, Cecilia and Juristo, Natalia},
  title   = {Crossover Designs in Software Engineering Experiments:
             Benefits and Perils},
  journal = {IEEE Transactions on Software Engineering},
  year    = {2016},
  volume  = {42},
  number  = {2},
  pages   = {120--135},
  doi     = {10.1109/TSE.2015.2467378}
}

@article{vasileiou2026knowledge,
  author  = {Vasileiou, Zoe and Kumara, Indika and
             Meditskos, Georgios and Tokmakov, Kamil and
             Radolovi{\'c}, Dragan and
             Gorro{\~n}ogoitia Cruz, Jes{\'u}s and
             Di Nitto, Elisabetta and Tamburri, Damian Andrew and
             Van Den Heuvel, Willem-Jan and Vrochidis, Stefanos},
  title   = {A Knowledge-Based Approach for Guided Development
             of Infrastructure as Code},
  journal = {Software and Systems Modeling},
  year    = {2026},
  volume  = {25},
  pages   = {515--548},
  doi     = {10.1007/s10270-025-01294-1}
}

\end{document}